\documentclass{aa}

\usepackage[utf8]{inputenc}
\usepackage[T1]{fontenc}
\usepackage[english]{babel}
\usepackage{amsmath}
\usepackage{amssymb}
\usepackage{bm}
\usepackage{physics}
\usepackage{graphicx}
\usepackage{float}
\usepackage{dblfloatfix}
\usepackage[labelfont=bf,labelsep=period]{caption}
\usepackage{subcaption}
\usepackage{textcomp}
\usepackage[dvipsnames,svgnames,table]{xcolor}

\definecolor{burningsand}{RGB}{220,148,129}
\definecolor{pink}{RGB}{245,39,245}

\usepackage[colorlinks=true,allcolors=blue]{hyperref}

\usepackage{eso-pic}
\AddToShipoutPictureBG*{
  \AtPageUpperLeft{
    \hspace{\paperwidth}
    \raisebox{-2.8cm}{
      \makebox[0pt][r]{IFT-UAM/CSIC 2026/193 \hspace{1.5cm}}
    }
  }
}
\usepackage[nameinlink]{cleveref}
\crefname{equation}{Eq.}{Eqs.}
\Crefname{equation}{Equation}{Equations}
\crefname{figure}{Fig.}{Figs.}
\Crefname{figure}{Figure}{Figures}
\crefname{section}{Sect.}{Sects.}
\Crefname{section}{Section}{Sections}
\crefname{subsection}{Sect.}{Sects.}
\Crefname{subsection}{Section}{Sections}
\crefname{subsubsection}{Sect.}{Sects.}
\Crefname{subsubsection}{Section}{Sections}
\crefname{table}{Table}{Tables}
\Crefname{table}{Table}{Tables}

\begin{document}

\title{Testing Statistical Isotropy in the Cosmic Microwave Background with aGNNostic}
\titlerunning{Testing Statistical Isotropy in the CMB with aGNNostic}

\author{Óscar {Marzal Bardón}\inst{1,2}\fnmsep\thanks{oscar.marzal@estudiante.uam.es}
\and
Javier {Carrón Duque}\inst{1}\fnmsep\thanks{javier.carron@csic.es}
}

\institute{Instituto de Física Teórica UAM-CSIC, Campus de Cantoblanco, 28049 Madrid, Spain
\and
Departamento de Física Teórica, Universidad Autónoma de Madrid, 28049 Madrid, Spain
}

\abstract
{
Statistical isotropy is a foundational assumption of $\Lambda$CDM, but persistent unexplained features in the largest scales of the cosmic microwave background (CMB) motivate the search for models that break it. Given that the orientation of any such model is unknown, a robust test of isotropy should be invariant under rotations of the sky.
}{
We present \texttt{aGNNostic}, a graph neural network (GNN) for orientation-agnostic statistical tests of isotropy in the CMB. We test its performance and assess the relative importance of geometric and spectral information across four different models.
}{
With full-sky CMB realizations ($\ell_{\textrm{max}}=20$), we compute the multipole vectors (MVs) and build a sparse graph from their pairwise distances, ensuring invariance to $SO(3)$ (and, more generally, $O(3)$) by construction. Using a transformer-based GNN, we classify CMB realizations between isotropic or anisotropic cosmologies, evaluating four different anisotropic models: a cubic 3-torus cosmic topology, a Bianchi VII$_0$ vector-mode cosmology, and dipolar and quadrupolar modulations.
}{
Using only rotationally invariant geometric information, \texttt{aGNNostic} can distinguish all four models from isotropic $\Lambda$CDM, reaching $70\%$ accuracy at torus size $L = 0.45$ (in units of the last-scattering surface diameter), Bianchi amplitude $\eta = 0.80$, and modulation amplitudes $A_{\mathrm{dip}} = 0.25$ and $A_{\mathrm{quad}} = 0.35$. Additionally including $C_{\ell}$ information does not change the modulation thresholds, but significantly improves sensitivity to physical models ($L=0.75$ for the torus, $\eta=0.45$ for Bianchi).
}{
Geometric information alone is sufficient to detect each of the four anisotropic signatures in a rotationally invariant way, while the angular power spectrum adds sensitivity only for the physical models. Comparing networks with and without $C_{\ell}$ thus separates geometric from spectral information, and provides a basis for future extensions to polarization and realistic observational effects.}


\maketitle
\nolinenumbers

\section{Introduction}
\label{sec:intro}

The Cosmological Principle is a foundational assumption of the standard cosmological model, $\Lambda$CDM, stating that the Universe is statistically homogeneous and isotropic on large scales. The corresponding spacetime is described by the Friedmann–Lemaître–Robertson–Walker (FLRW) metric,
\begin{equation}
    \mathrm{d}s^2=-\mathrm{d}t^2+a^2(t)\left[\frac{\mathrm{d}r^2}{1-Kr^2}+r^2\left(\mathrm{d}\theta^2+\sin^2\theta\,\mathrm{d}\phi^2\right)\right]\,,
    \label{eq:flrw}
\end{equation}
where $a(t)$ is the scale factor and $K$ the spatial curvature, which observations constrain to be compatible with zero \citep{PlanckCollab:2018parameters}. In particular, this implies that cosmological perturbations are a statistically isotropic and homogeneous field; the cosmic microwave background (CMB) inherits this statistical isotropy. This means that the spherical harmonic coefficients are zero-mean, statistically independent, and their variance does not depend on $m$:
\begin{align}
    \langle a_{\ell m}\rangle&=0\,, \\
    \langle a_{\ell m}\,a_{\ell' m'}^{*}\rangle&=C_{\ell}\,\delta_{\ell\ell'}\delta_{mm'}\,.
    \label{eq:alm_E18}
\end{align}
Since the CMB is well described as a Gaussian field, the angular power spectrum $C_{\ell}$ provides a complete statistical description of the CMB anisotropies. However, persistent deviations appear at the largest angular scales, including a hemispherical asymmetry in the variance of the perturbations, an alignment between the lowest-order multipoles, a power deficit at large scales, and an apparent difference between even and odd multipoles \citep{Planck:2014_anomalies, Schwarz:2016, Planck:2019_anomalies}. Each of them has only moderate significance on its own, but their joint probability under $\Lambda$CDM has been reported to be $\lesssim3\times10^{-8}$ \citep{Jones:2026}. Further discrepancies have been found in the large-scale structure as well, including an incompatibility between the kinematic dipole as measured from the CMB and from galaxy number counts \citep{Secrest:2020_Dipole, Secrest:2022_Dipole}, and claimed detections of ultra-large structures \citep{Lopez:2022_Arc, Lopez:2024_Ring, Lopez:2026_Ring}. These features are not conclusive evidence of new physics, but they justify the search for mechanisms that break statistical isotropy and tools capable of recognizing them.

The possible physical mechanisms that break statistical isotropy differ in origin and statistical structure. A non-trivial spatial topology, such as the three-dimensional torus (also called $E_1$), discretizes the eigenmodes of the Laplacian and couples $a_{\ell m}$ coefficients that would otherwise be independent, making the covariance matrix no longer diagonal \citep{Riazuelo:2004, COMPACT:2023_IIa, COMPACT:2026_Nature}. Another possibility is given by spatially homogeneous but anisotropic cosmological models, such as the Bianchi models. In particular, Bianchi VII$_0$ produces a deterministic spiral pattern that adds to the stochastic $\Lambda$CDM fluctuations and shifts the mean of the field without modifying its covariance \citep{Barrow:1985,Pereira:2019}. Alternatively, dipole and quadrupole modulations are phenomenological parametrizations in which the amplitude of fluctuations varies with direction and in which neighbouring modes are coupled \citep{Gordon:2005dipole, Prunet:2005dipole, Eriksen:2004, Eriksen:2007}. Other mechanisms that break statistical isotropy include a preferred direction in the primordial power spectrum from anisotropic inflation \citep{Ackerman:2007_Inflation, Watanabe:2009_Inflation, Fujita:2017_AniInflation}, primordial magnetic fields \citep{Barrow:1997_PMF, Enqvist:1998_PMF, LiteBIRD:2024_PMF, Castro:2025_GNN}, and topologies with spherical or hyperbolic spatial sections \citep{Luminet:2008_SH, COMPACT:2026_lens}. In this work we focus on four representative cases, the $E_1$ torus, Bianchi VII$_0$, and the dipole and quadrupole modulations, although the method applies to any model that produces a set of $a_{\ell m}$. In all cases, the orientation of the anisotropy with respect to our reference frame is unknown.

In this context, it will be useful to use multipole vectors (MVs) to represent the CMB fields \citep{Copi:mvs, Katz:2004_mvs}. Each multipole $\ell$ is described by $\ell$ headless unit vectors on the sphere and a single amplitude per multipole. MVs rotate coherently with the map, so that the pairwise angular separations remain invariant under global rotations and flips of the sky. This advantage holds in both directions: having all the pairwise distances and the amplitude allows for the exact reconstruction of the field except for an arbitrary rotation and/or flip. Building a graph from this representation therefore encodes the relative geometry of the anisotropies in a way that does not depend on the choice of reference frame: the graph is unchanged under any rotation or reflection of the sky, i.e., under any element of $O(3)$.

As the information is mostly contained in the distance between the MVs, graph neural networks (GNNs) present themselves as a natural structure to encode and exploit this information \citep{Scarselli:2009_GNN, Battaglia:2018_GNN, Cranmer:2019_GNN, Cranmer:2020_GNN}. They process the input through message passing, where the information of each node and link influences its neighbours at each step. This kind of neural network has recently gained significant popularity in Cosmology, with multiple applications such as the inference of cosmological parameters like $\Omega_{\rm m}$ from galaxy and halo catalogues \citep{Villanueva-Domingo:2022_GNN_cosmic, Shao:2022_GNN, deSanti:2023_GNN, Lee:2025_GNN}, the prediction of halo properties and the benchmarking of GNNs for cosmological tasks \citep{Villanueva-Domingo:2021_GNN_halo, Huang:2025_GNN}, and the recovery and analysis of the CMB \citep{Adams:2023_GNN, Castro:2025_GNN}.

In this work, we develop a procedure to identify anisotropic cosmological models from the CMB. We transform the input CMB maps into their MV representations, build a graph from them which contains all the information invariant to rotations, and process the graphs with a GNN. The output is a classification between an isotropic $\Lambda$CDM and the anisotropic model under study. We apply it to four different scenarios: an $E_1$ topology, a Bianchi VII$_0$ metric, and a dipole and quadrupole modulation. We compare all models with the same data-generation method, representation and architecture. Since the graphs contain no information about the absolute orientation, any discrimination must rely on the relative geometry of the MVs, and we show that a single architecture can in this way distinguish each of the four scenarios from the isotropic $\Lambda$CDM sky. We characterize how the classification accuracy varies with the amplitude of the anisotropy, down to the level at which the signal becomes indistinguishable from chance, and we compare different pooling strategies and the inclusion of spectral information.

The paper is organized as follows. In \Cref{sec:methodology}, we present the pipeline, detailing the multipole vector formalism, the graph construction and the GNN architecture.  In \Cref{sec:models}, we describe the cosmological models and the generation of the simulations. In \Cref{sec:discussion}, we report and discuss the results, including the accuracy of the GNN, its dependence on the amplitude through its model parameters, and the comparison between architectures and inputs. Finally, in \Cref{sec:conclusions}, we present the conclusions.

\section{Methodology}
\label{sec:methodology}

The pipeline we propose to identify a loss of statistical isotropy in a rotation-independent way, which we name \texttt{aGNNostic}\footnote{Code freely available at:  \url{https://github.com/oscarbrdn/aGNNostic}.}, can be summarized as follows. We generate many realizations of the isotropic $\Lambda$CDM model and an anisotropic cosmological model, obtaining their respective $a_{\ell m}$. Each realization is then decomposed into MVs, from which we build a graph in which each node represents a MV and each edge contains the geodesic distance between them. This yields a dataset of graphs, one per realization, which serve as input to a GNN whose goal is to identify realizations produced by an anisotropic cosmological model. Each of these steps is detailed in the following.

\subsection{From map to vectors: Multipole Vectors (MVs)}
\label{subsec:map2vector}

Spherical data can be represented in different ways, the most common being the map in pixel space, and the spherical harmonic coefficients $a_{\ell m}$. Both change under a rotation, either rigidly or by mixing $m$ through the Wigner $D$-matrices, respectively. These symmetries are generally difficult for a neural network to learn, and any statistic built from them inherits this dependence, which is a problem for an analysis of isotropy \citep{COMPACT:2024_ML}. Although several architectures have been developed to achieve rotational equivariance on spherical maps \citep{Cohen:2018_SphericalCNN,Perraudin:2018_DS,Defferrard:2020_DS}, they typically involve trade-offs between computational efficiency, exact equivariance, and the expressiveness of convolutional kernels. In particular, graph-based approaches such as \texttt{DeepSphere} achieve approximate rotational equivariance by restricting their convolutional filters to be isotropic. To bypass these limitations and build rotational invariance directly into the input representation, we instead adopt an alternative representation based on \emph{Multipole Vectors} (MVs) and construct features from their pairwise angular separations. This formalism dates back to \citet{Maxwell:mvs} and was later reintroduced in cosmology by \citet{Copi:mvs}.

The MVs are a set of unit headless vectors, $\ell$ per multipole, $\{\hat{\bm{v}}_{1}^{(\ell)},...,\hat{\bm{v}}_{\ell}^{(\ell)}\}$. For any field on the sphere, $\Theta(\bm{\hat{n}})$, we can decompose in terms of the MVs and a real scalar per multipole, $\lambda_{\ell}$, as
\begin{equation}
    \Theta(\bm{\hat{n}})=\sum_{\ell}\left.\lambda_{\ell}\nabla_{\bm{v_1}}\nabla_{\bm{v_2}}...\nabla_{\bm{v_{\ell}}}\,\dfrac{1}{r}\right|_{r=1} \,.
    \label{eq:mvs}
\end{equation}

MVs are headless unit vectors on $\mathbb{R}^3$, or equivalently, points on $S^2/\mathbb{Z}_2$. They rotate rigidly and their pairwise distances do not depend on any external reference frame, which allows the network to learn the intrinsic structure rather than specific orientations. Furthermore, like $a_{\ell m}$, MVs are non-local, i.e., their position depends on the entire field, not on the values of the field on points close to each MV; this allows the network to learn large-scale correlations, a key strength in the study of large-scale anisotropy.

MVs are extracted from $a_{\ell m}$ with the \texttt{polyMV} algorithm \citep{Pereira:code,Pereira:MVS_I,Pereira:MVS_II}, which takes the set of $a_{\ell m}$ of each multipole $\ell$ and, from the roots of the polynomial
\begin{equation}
    P_{\ell}(z)=\sum_{m=-\ell}^{\ell}\sqrt{\binom{2\ell}{\ell+m}}\,a_{\ell m}\,z^{\ell+m}\,,
    \label{eq:pol_mvs}
\end{equation}
which has $2\ell$ complex roots, returns $2\ell$ pairs $(\theta_i,\phi_i)$ on $S^2$, which form $\ell$ antipodal pairs, i.e., the $\ell$ MVs of that multipole.\footnote{The scalar $\lambda_\ell$ cannot be recovered from the roots of the polynomial, but it is determined by $C_\ell$ up to a sign, $\pm1$.}

\Cref{eq:pol_mvs} is homogeneous in the $a_{\ell m}$, a common non-zero rescaling of all the coefficients of a given multipole multiplies $P_\ell(z)$ by a constant and leaves its roots unchanged. The MV directions therefore do not retain the overall amplitude of the multipole, which is carried by $\lambda_\ell$ (\cref{eq:mvs}) and, hence, by the angular power spectrum. For a statistically isotropic Gaussian field we can write $a_{\ell m}=\sqrt{C_\ell}\,\xi_{\ell m}$, where the $\xi_{\ell m}$ have unit variance, a distribution independent of $C_\ell$, and are uncorrelated for different $\ell$ and $m$. Then $P_\ell(z)=\sqrt{C_\ell}\,P_\ell^{(\xi)}(z)$, and the factor $\sqrt{C_\ell}$ does not change the roots. Consequently, under statistical isotropy, the distribution of the MVs does not depend on the $C_\ell$, and the MVs of different multipoles are independent of each other. Models that break statistical isotropy can introduce correlations between arbitrary MVs, both within and across multipoles, and between the MVs and the power spectrum.

\subsection{From vectors to graph}
\label{subsec:vector2graph}

Once the set of MVs, $\{\hat{\bm{v}}_i^{(\ell)}\}$, has been extracted for each realization in the range $\ell\in[2,20]$, we build a graph $\mathcal{G}=(\mathcal{V},\mathcal{E})$ that encodes the geometric distances between MVs both within and across different multipoles, allowing the network to capture potential cross-scale correlations arising from statistical anisotropy. 

Each individual MV acts as a node of the graph, giving a total of $N=(\ell_{\max}+2)(\ell_{\max}-1)/2$ nodes per realization, i.e. $209$ nodes for $\ell_{\max}=20$. Each node in $\mathcal{V}$ is assigned a feature vector defined as
\begin{equation}
    \bm{h}_{i}=\left[\,\frac{\ell-\ell_{\min}}{\ell_{\max}-\ell_{\min}}\,\right]\,,
    \label{eq:feature_vector_simple}
\end{equation}
where $\ell$ is rescaled to $[0,1]$ (min-max normalization).

The edge vectors of the graph have two dimensions,
\begin{equation}
    \bm{e}_{ij}=\left[\,d(\hat{\bm{v}}_i,\hat{\bm{v}}_j), \,\Delta\ell_{ij}\,\right],\quad \Delta\ell_{ij}=|\ell_i-\ell_j|\in\{0,1\}\,,
    \label{eq:edge_vector}
\end{equation}
for all $(i,j)\in\mathcal{E}$, where one of the components is the geodesic distance between two MVs, $\hat{\bm{v}}_i$ and $\hat{\bm{v}}_j$,
\begin{equation}
    d(\hat{\bm{v}}_i, \hat{\bm{v}}_j)=\arccos\big(\left|\hat{\bm{v}}_i\cdot\hat{\bm{v}}_j\right|\big)\,,
    \label{eq:geodesic_distance}
\end{equation}
and the second is the difference in multipole between the two nodes.

A fully-connected graph would scale the number of edges as $\mathcal{O}(N^2)$, introducing a significant redundancy in some of the information present in the graph; this introduces a risk of diluting other information and making the training more difficult. We therefore implement a $k$-nearest-neighbour ($k$-NN) connectivity \citep{Cover:1967kNN}, a standard way of building sparse graphs from geometric data \citep{Wang:2019kNN}. Its use is common in cosmology, where nearest-neighbour statistics have been introduced as summary statistics of clustering \citep{Banerjee:2021kNN_cosmology} and used to infer cosmological parameters \citep{Chatterjee:2026kNN_cosmology}.

It is structured on two levels:
\begin{enumerate}
    \item \textbf{Intra-multipole connections:} each node is connected to its $k_{\rm intra}$ nearest neighbours within its own multipole $\ell$.
    \item \textbf{Inter-multipole connections:} each node is connected to its $k_{\rm inter}$ nearest neighbours in the adjacent multipole $\ell\pm1$.
\end{enumerate}
Therefore, the second component of $\bm{e}_{ij}$, $\Delta\ell$, takes the value $0$ for intra-multipole links and $1$ for inter-multipole links (\cref{eq:edge_vector}). 
In this work we use $k_{\rm intra}=k_{\rm inter}=8$. For multipoles with fewer than $k_{\rm intra}+1$ vectors (the lowest $\ell$), each node is connected to all the other vectors of its multipole.

\begin{figure*}[htbp]
    \centering
    \makebox[\textwidth][c]{\includegraphics[width=1\textwidth]{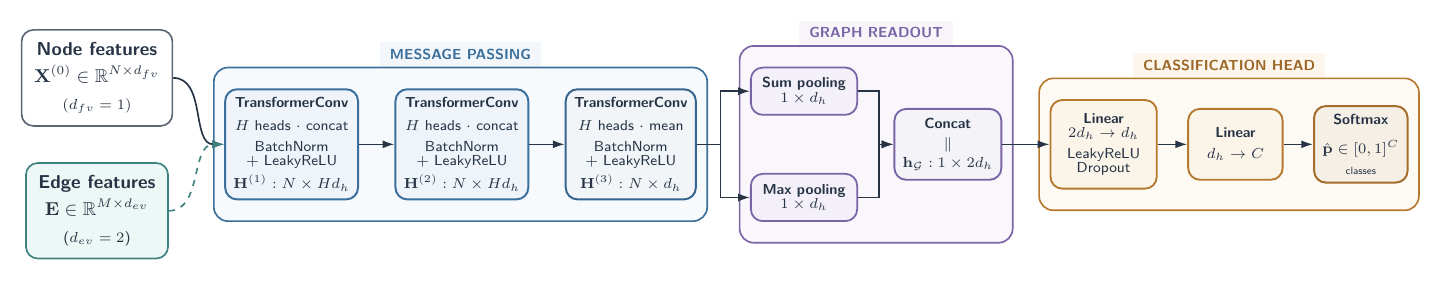}}
    \caption{Architecture of the Graph Neural Network for a graph with $N$ nodes connected by $M$ edges.}
    \label{fig:gnn_arquitecture}
\end{figure*}\par

\subsection{From graph to Cosmology: Graph Neural Networks (GNNs)}
\label{subsec:gnn}

The graphs built from the multipole vectors are the input to a GNN implemented with the \texttt{PyTorch Geometric} library \citep{Fey:2019_PTGeo_I, Fey:2025_PTGeo_II}. The architecture is based on the \texttt{TransformerConv} operator \citep{shi:2021transformer,vaswani:2023transformer}, which uses a multihead attention mechanism to aggregate information from neighbouring nodes while incorporating edge attributes into the message-passing process, rather than just using them as weights. We also tested other message-passing operators that use edge features, namely \texttt{GINEConv} \citep{HU:GINE} and \texttt{NNConv} \citep{Gilmer:NNConv}, but their results do not match those obtained with \texttt{TransformerConv}, so we adopted the latter.

Since the CMB has no preferred orientation, a test of statistical isotropy should not depend on the orientation of the sky. A common way to enforce this is to build the symmetry into the network, with layers that are equivariant under rotations, as in group-equivariant \citep{Cohen:2016_GCNN} and spherical CNNs \citep{Cohen:2018_SphericalCNN,Williamson:2026_SO3CNN}, or in equivariant graph networks \citep{Satorras:2021_EGNN}. Here we follow a complementary route and impose the symmetry on the data representation. The MVs rotate rigidly with the sky, so any quantity built from them without reference to a frame, such as the angular separation between two MVs, is invariant under rotations (and under reflections, since MVs are headless). Our graphs contain only such quantities: the multipole order $\ell$, the geodesic distances between MVs, used as edge attributes, and, in one variant, the ratio $\hat{C}_{\ell}^{\rm Model}/C_\ell^{\rm th}$. The GNN is therefore invariant by construction, without equivariant layers or rotation augmentation, and any message-passing architecture can be used. The price is that the absolute orientation is discarded, as is the handedness of the configuration: the network cannot distinguish a configuration of MVs from its mirror image.

Let $\bm{h}_i^{(k)}$ be the representation of node $i$ at layer $k$, and let $\bm{e}_{ij}$ be the attribute vector of the edge connecting nodes $i$ and $j$. For each attention head $q$, the attention coefficient assigned to the message sent from node $j$ to node $i$ is
\begin{equation}
    \alpha_{ij}^{(q,k)}=\underset{j\in\mathcal{N}(i)}{\mathrm{sftmx}}\left[\frac{\left(W_Q^{(q,k)}\bm{h}_i^{(k)}\right)^{T}\left(W_K^{(q,k)}\bm{h}_j^{(k)}+W_E^{(q,k)}\bm{e}_{ij}\right)}{\sqrt{d_{h}}}\right]\
    \label{eq:softmax}
\end{equation}
where $\mathcal{N}(i)$ is the set of ($k$-NN) neighbours of node $i$, $d_h$ is the dimension of the attention head, and $\{W_Q, W_K, W_E\}$ are trainable projection matrices. The softmax normalization is performed over the neighbours of each node. The edge attributes contribute both to the attention coefficients and to the transmitted messages, which is crucial given the geometric information they carry:
\begin{equation}
    \bm{m}_{ij}^{(q,k)}=\alpha_{ij}^{(q,k)}\,\left(W_V^{(q,k)}\bm{h}_j^{(k)}+W_E^{(q,k)}\bm{e}_{ij}\right)\,,
    \label{eq:messagepassing}
\end{equation}
where $W_V$ is another trainable projection matrix. The messages are summed over the neighbourhood of each node and combined across the attention heads by concatenation or averaging, depending on the layer configuration. In addition, the update incorporates a learned projection of the node's own representation.

The GNN consists of three consecutive \texttt{TransformerConv} layers, each with $H=4$ attention heads and $d_h=16$ output features per head (see \cref{fig:gnn_arquitecture}). In the first two layers the head outputs are concatenated, while in the last one they are averaged. For an initial one-dimensional feature vector, the dimensional progression is
\begin{equation}
    \mathbb{R}^{1}\,\xrightarrow[\text{concat}]{\text{Transformer}}\,
    \mathbb{R}^{64}\,\xrightarrow[\text{concat}]{\text{Transformer}}\,
    \mathbb{R}^{64}\,\xrightarrow[\text{mean}]{\text{Transformer}}\,
    \mathbb{R}^{16}\,.
    \label{eq:dimensionprogresion_transformer}
\end{equation}
Thus, the initial scalar feature of each node is lifted to a $64$-dimensional representation. The second layer preserves this dimensionality, while the third produces a $16$-dimensional representation per node. Each layer propagates information through the neighbourhood $\mathcal{N}(i)$ of the graph, so that the final representations incorporate structural information accumulated over three message-passing steps.

After each graph convolution we apply batch normalization to the node representations, followed by a \texttt{LeakyReLU} activation with negative slope $0.01$. These operations are used in all three message-passing layers.

In order to obtain a global representation of the graph, we apply pooling: the final node representations, $\bm{h}_i^{(3)}\in\mathbb{R}^{16}$, are aggregated in parallel through two operations invariant to node ordering:
\begin{gather}
    1.\;\text{Global sum pooling:}\quad\bm{h}_{\rm sum}=\sum_{i\in\mathcal{V}}\bm{h}_i^{(3)}\\
    2.\;\text{Global max pooling:}\quad\bm{h}_{\rm max}=\underset{i\in\mathcal{V}}{\max}\,\bm{h}_i^{(3)}
    \label{eq:pooling_operations}
\end{gather}
where the maximum is taken component-wise. The concatenation of both vectors yields the global representation
\begin{equation}
    \bm{h}_{\mathcal{G}}=[\bm{h}_{\rm sum}\,\Vert\,\bm{h}_{\rm max}]\in\mathbb{R}^{32}\,.
    \label{eq:pooling}
\end{equation}
This combination provides two complementary descriptions of the node representations: one based on global aggregation and one that retains the maximum activation of each feature.

Finally, the graph representation is fed into a classifier made of two fully connected layers,
\begin{equation}
    \mathbb{R}^{32}\,\xrightarrow{\text{Linear}}\,
    \mathbb{R}^{16}\,\xrightarrow{\text{Linear}}\,
    \mathbb{R}^{2}\,,
    \label{eq:dimensionprogresion_graph}
\end{equation}
where the two outputs correspond to the two classes of the classification task. A \texttt{LeakyReLU} activation follows the first linear layer and, between the two linear layers, we apply dropout with probability $p=0.5$ during training to prevent overfitting \citep{hinton:2012}. The output layer produces a vector of logits, from which a probability distribution over the classes is obtained through a softmax.

We train the network by minimizing the categorical cross-entropy loss with the Adam optimizer \citep{kingma:2017adam}. For a batch $\mathcal{B}$ of graphs with one-hot labels $y_{i,c}$ and predicted class probabilities $p_{i,c}$ (obtained from the network logits through a softmax), the loss is
\begin{equation}
    \mathcal{L}=-\frac{1}{|\mathcal{B}|}\sum_{i\in\mathcal{B}}\sum_{c=1}^{C}y_{i,c}\,\log p_{i,c}\,,
    \label{eq:entropy}
\end{equation}
with $C=2$ classes. The softmax probabilities are also used to interpret the model predictions.

For each cosmic model and amplitude, we split the dataset of $10^{5}$ graphs per class at random into $80\%$ for training and $20\%$ for testing. The test graphs are never seen by the GNN during training, and the accuracies reported in \cref{sec:discussion} are computed on them. The GNN is trained for $20$ epochs with a batch size of $32$, using the Adam optimizer with a learning rate of $5\times 10^{-4}$ and a weight decay of $10^{-5}$. The number of epochs and the size of the dataset were chosen for practical reasons, namely the computing time available. The performance could further improve with longer training, but we limit ourselves to these values because we are interested in the behaviour of the accuracy as a function of the amplitude of the anisotropy rather than in its exact values; we performed limited testing checking that the accuracy did not significantly improve with larger datasets.

\subsubsection{Architecture extensions: the role of $C_\ell$}
\label{subsubsec:gnn_cls}
The baseline architecture described above (see \cref{fig:gnn_arquitecture}) relies exclusively on the geometric information encoded in the MVs graphs. Although the MVs encode all the directional information of the data (similar to the phases of the $a_{\ell m}$), they do not contain information related to the angular power spectrum (\cref{eq:mvs}), which is instead encoded in the parameters $\lambda_\ell$. This may be desirable in some circumstances, e.g., when we know how to optimally analyse the effect of a model in the power spectrum and we want a fully independent measurement from the MVs. However, in other cases it is beneficial to merge all possible information into the algorithm. Therefore, we introduce an extended architecture that includes the power spectrum, equivalent to $\lambda_\ell$ up to a sign. This will also allow us to study the gain or loss of performance when including or ignoring the angular power spectrum.

We include the angular power spectrum information in two ways. First, we extend the node feature to include the power spectrum associated with the multipole corresponding to each node. Specifically, for each node $i$, associated with multipole $\ell$, we change \cref{eq:feature_vector_simple} by a two-dimensional feature vector
\begin{equation}
    \bm{h}_{i}=\left[\,\frac{\ell-\ell_{\min}}{\ell_{\max}-\ell_{\min}},\dfrac{\hat{C}_{\ell}^{\rm Model}}{C_{\ell}^{\Lambda\rm CDM,th}}\right]\,,
    \label{eq:feature_vector_complex}
\end{equation}
where the new second component is the angular power spectrum of the corresponding cosmological model realization, $\hat C_{\ell}^{\rm Model}$, normalized by the theoretical $\Lambda$CDM spectrum obtained with \texttt{CAMB}. This normalization expresses the power at each multipole relative to the theoretical reference spectrum, preserving information about power excesses and deficits while reducing the GNN reliance on absolute power-spectrum amplitudes as a shortcut for classification \citep{Geirhos:shortcut}. The node features therefore combine multipole-scale information with the spectral signature of each realization.

We also modify the global pooling stage \cref{eq:pooling} to incorporate the angular power spectrum of each realization explicitly. In addition to the global sum and max pooling operations, we concatenate the 19 normalized ($\{\hat C_{\ell=2}^{\rm Model},...,\hat C_{\ell=20}^{\rm Model}\}$) power spectrum values. The resulting representation at this graph level is
\begin{equation}
    \bm{h}_{\mathcal{G}}=[\,\bm{h}_{\rm sum}\,\Vert\,\bm{h}_{\rm max}\,\Vert\,\left[C_{\ell}^{\rm Model}\right]_{\ell=2...20}\,]\in\mathbb{R}^{32+19}\,,
    \label{eq:alternative_pooling}
\end{equation}
where $C_{\ell}^{\rm Model}={\hat C_{\ell}^{\rm Model}}/\,{C_{\ell}^{\Lambda\rm CDM,th}}$.

This representation combines learned geometric features extracted by message passing, global information about the node activations and explicit spectral information from the input realization. The classifier is consequently modified to accept a 51-dimensional input instead of the original 32-dimensional representation.

\section{Models and simulations}
\label{sec:models}

There are many cosmological models in the literature which break the assumption of statistical isotropy. We select four representative models to test our algorithm, including two physical models and two phenomenological models. For the physical models, we consider a simple example of a non-trivial topology of the Universe, specifically assuming a so-called cubic torus topology; we also consider a non-FLRW background metric, specifically considering a Bianchi VII$_0$ metric. As phenomenological models, we consider two kinds of modulating fields, where the observed CMB is modeled as a multiplication of an isotropic CMB realization with a fixed field; we separately consider dipolar and quadrupolar modulation.

To train and assess the ability of the GNN to detect anisotropy, we first build a dataset with a large number of realizations for each cosmological model. Training and validating the network requires both realizations of anisotropic models and a reference sample of the standard isotropic $\Lambda$CDM, which always acts as the null hypothesis. All simulations share a lower multipole cutoff, $\ell_{\min}=2$. We explicitly discard the monopole $(\ell=0)$, which carries no information on primordial fluctuations, and the dipole $(\ell=1)$, which is dominated by the kinematic Doppler effect induced by the peculiar motion of our Local Group with respect to the CMB rest frame \citep{Kogut:1993_dipole}. All simulations in this work share an upper multipole cutoff, $\ell_{\max}=20$ (angular scales $\theta\gtrsim 9^\circ$). This choice restricts the analysis to the largest angular scales, where the models have the largest imprint and the anomalies of statistical isotropy have been reported \citep{Schwarz:2016,Planck:2019_anomalies}, and keeps both the computation of the covariance matrices and the size of the graphs ($209$ nodes per realization) manageable.

\subsection{Isotropic $\Lambda$CDM}
\label{subsec:theory_lcdm}

The reference of our study, which always plays the role of the null hypothesis, is the statistically isotropic $\Lambda$CDM universe. In this case the temperature fluctuations are a Gaussian random field fully specified by its angular power spectrum, so the harmonic coefficients are independent, zero-mean Gaussian variables with covariance $\langle a_{\ell m}a^{*}_{\ell' m'}\rangle=C_\ell^{\Lambda\rm CDM}\,\delta_{\ell\ell'}\delta_{mm'}$. This is the same formalism in which the anisotropic models considered in this work are described, with the difference that here the covariance matrix is diagonal. We compute $C_\ell^{\Lambda\rm CDM}$ for $2\le\ell\le20$ with \texttt{CAMB} \citep{Lewis:camb_I, Lewis:camb_II}, fixing the background cosmology to the Planck 2018 best fit \citep{PlanckCollab:2018parameters}: $H_0=67.5\,{\rm km\,s^{-1}\,Mpc^{-1}}$, $\Omega_{\rm b}h^2=0.022$, $\Omega_{\rm c}h^2=0.12$, $n_s=0.965$ and $A_s=2\times10^{-9}$, with the remaining parameters at their \texttt{CAMB} default values. We then draw $10^{5}$ independent realizations of the set of coefficients $a_{\ell m}$. The same spectrum is used as the common reference $C_\ell^{\rm th}$ to normalize the empirical power spectrum of every realization, in the variant of the network that incorporates spectral information.

\subsection{Cosmic topology}
\label{subsec:theory_topology}

General Relativity describes the local geometry, but leaves the global topology undetermined. Even when assuming that the metric is flat FLRW everywhere (\cref{eq:flrw} with $K=0$), the topology of the Universe can be any of $18$ possibilities, only one of them is trivial, infinite in every direction, and statistically isotropic  \citep{lumiet:1995,Luminet1999}. This topology, called $E_{18}$, is commonly assumed in most of the cosmology literature, often implicitly. The other $17$ topologies induce a mild but specific anisotropic signal in the CMB and other cosmological observables.

In this work, we will use the cubic 3-torus, also known as $E_1$, of varying size $L_{E_{1}}=L\times L_{\textrm{LSS}}$, where $L_{\textrm{LSS}}$ is the diameter of the last scattering surface and $L$ is of order $1$. This manifold can be thought as a cube with periodic boundary conditions, or a cubic domain repeating itself. It admits a flat FLRW as the background metric, and the perturbations behave similarly to the standard infinite case with one exception: perturbations must also respect the periodic boundary conditions. This means that the allowed $\bm{k}$ modes in this topology must be on a lattice:
\begin{equation}
    \bm{k}_{\bm{n}}=\frac{2\pi}{L_{E_1}}\,\bm{n}\,,\qquad
    \bm{n}\in\mathbb{Z}^3\setminus\{(0,0,0)\}\,.
    \label{eq:discrete_k}
\end{equation}

This lattice is not isotropic: e.g., the direction $(1,0,0)$ and the direction $(1,1,1)$ present different number density of allowed modes. This implies that the perturbations on this universe are not statistically isotropic. Furthermore, the lattice has a minimum wavenumber, $2\pi/L_{E_1}$, so perturbations larger than the fundamental cell do not exist, and perturbations of that wavelength only exist aligned with the fundamental cell. On top of the induced anisotropy, we therefore expect a lack of power at large scales when the size of the topology is smaller than the diameter of the last scatter surface. For more details on the mathematical formalism and applications, we refer the reader to the recent work from the COMPACT Collaboration: \citet{COMPACT:2023_IIa,COMPACT:2025_IIb}.

\begin{figure}
    \includegraphics[width=\hsize]{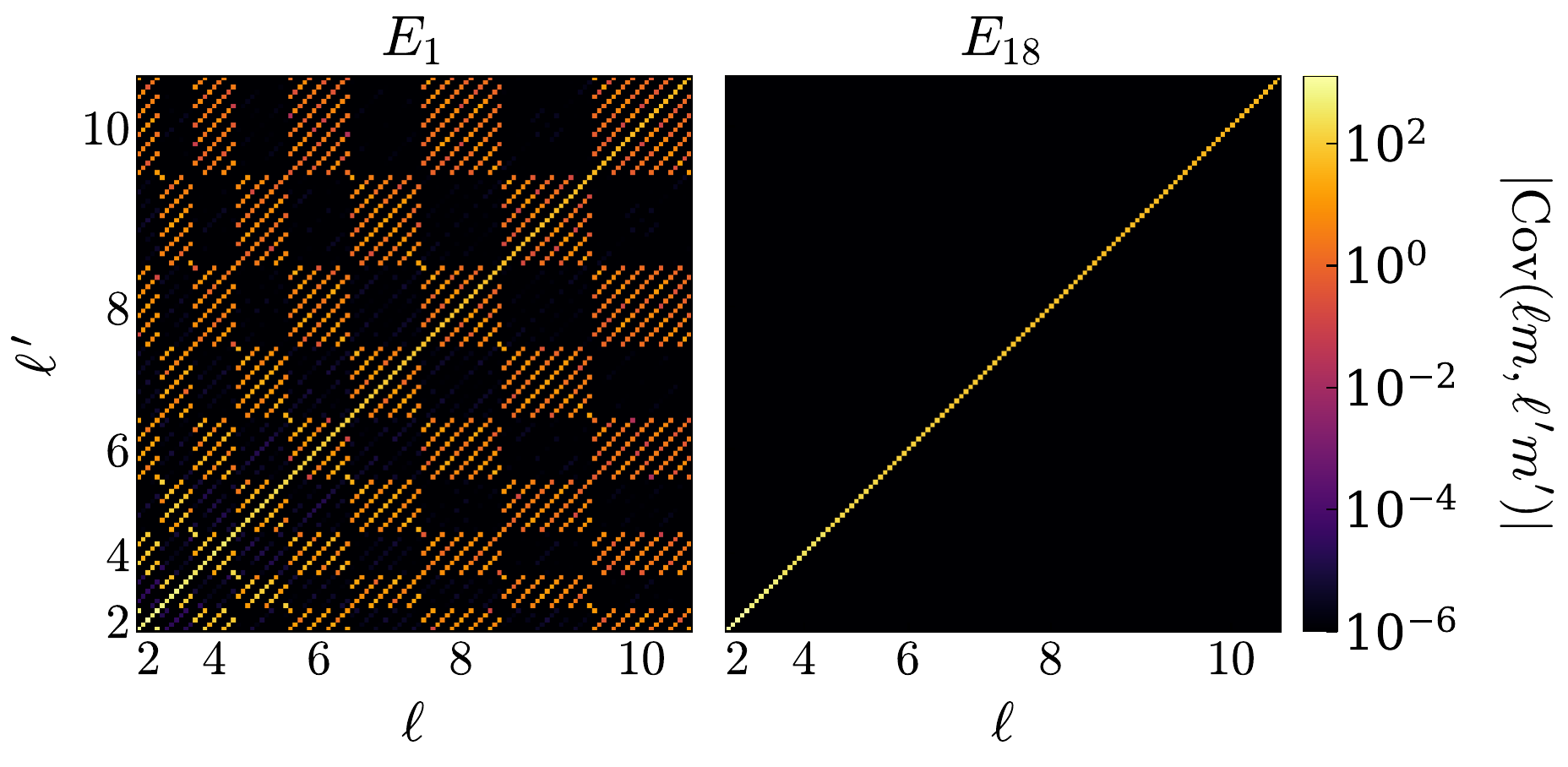}
    \caption{Covariance matrices $C_{\ell m\ell 'm'}^{TT}$ evaluated up to $\ell_{\max}=10$. \textit{Left:} compact $E_1$ topology, where the breaking of isotropy shows up through the non-zero off-diagonal elements. \textit{Right:} infinite covering space $E_{18}$ ($\Lambda$CDM), showing a strictly diagonal structure that reflects statistical isotropy.}
    \label{fig:cov_matrices}
\end{figure}

The main observational implication is that the CMB loses its statistical isotropy, and the $a_{\ell m}$ become correlated in a non-trivial way; different multipoles and $m$ become correlated. Additionally, for small topologies, the loss of power can reduce the value of the $C_\ell$ at low multipoles. In general, the covariance $C_{\ell m,\ell'm'}\equiv\langle a_{\ell m}a^{*}_{\ell'm'}\rangle$ is no longer of the form of \cref{eq:alm_E18}: it has non-zero off-diagonal elements, which couple different multipoles and different $m$, and its diagonal elements depend on $m$ and differ from the isotropic $C_\ell$ (see \cref{fig:cov_matrices}). As $L$ grows, the grid becomes denser and the isotropic $\Lambda$CDM sky is recovered. The orientation of the cell with respect to our sky is unknown, so the signal lies in the structure of the correlations and not in an absolute direction.

Computationally, we obtain the covariance matrix of $E_1$ with the \texttt{CMBtopology} code of the COMPACT collaboration \citep{COMPACT:code}, using transfer functions $\Delta_\ell(k)$ computed with \texttt{CAMB} for the Planck 2018 cosmological parameters \citep{PlanckCollab:2018parameters}.

\begin{figure*}[t]
    \centering
    \begin{subfigure}[b]{0.49\textwidth}
        \centering
        \includegraphics[width=\linewidth]{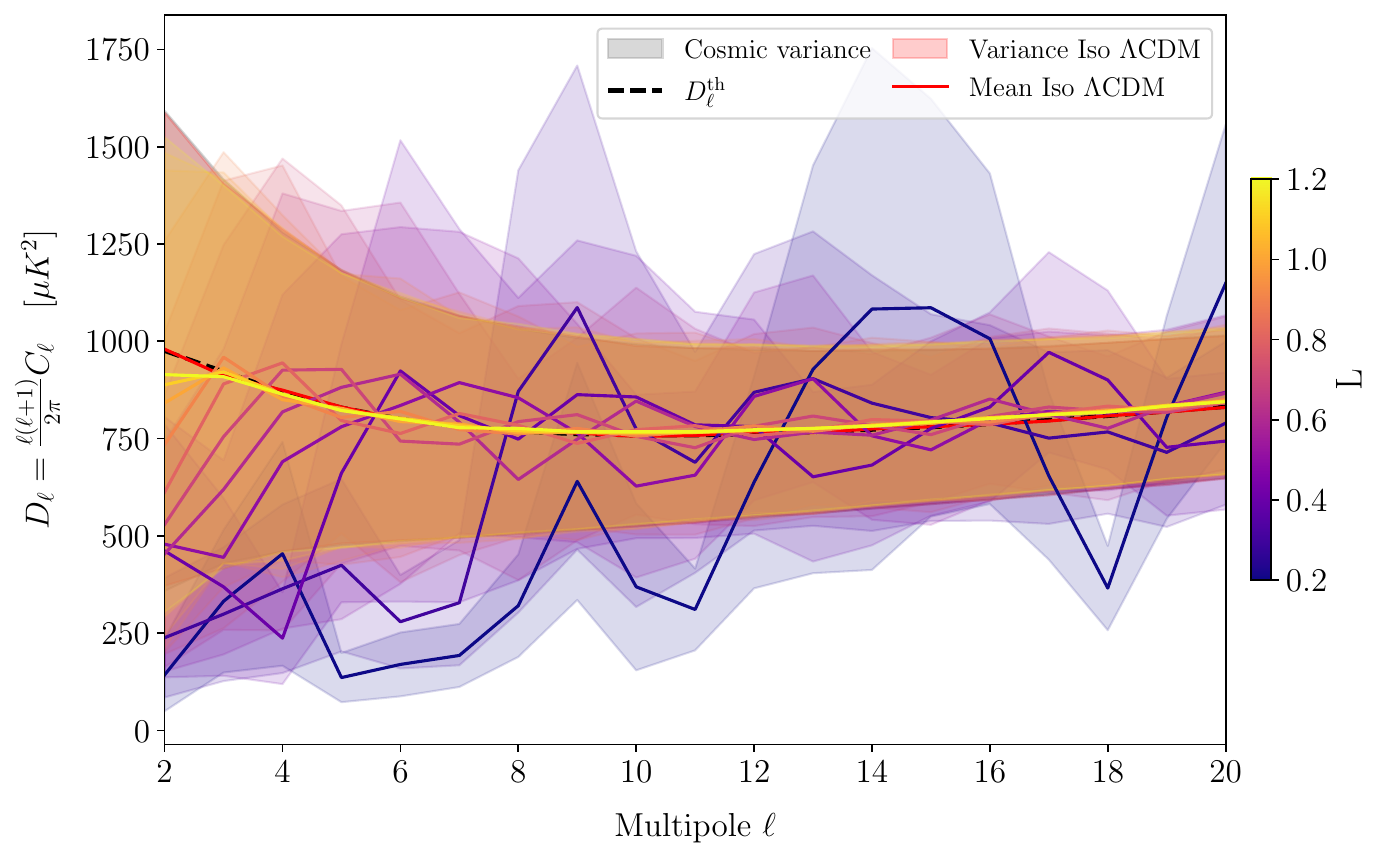}
        \caption{}
        \label{fig:power_spectrum_topology}
    \end{subfigure}
    \hfill
    \begin{subfigure}[b]{0.49\textwidth}
        \centering
        \includegraphics[width=\linewidth]{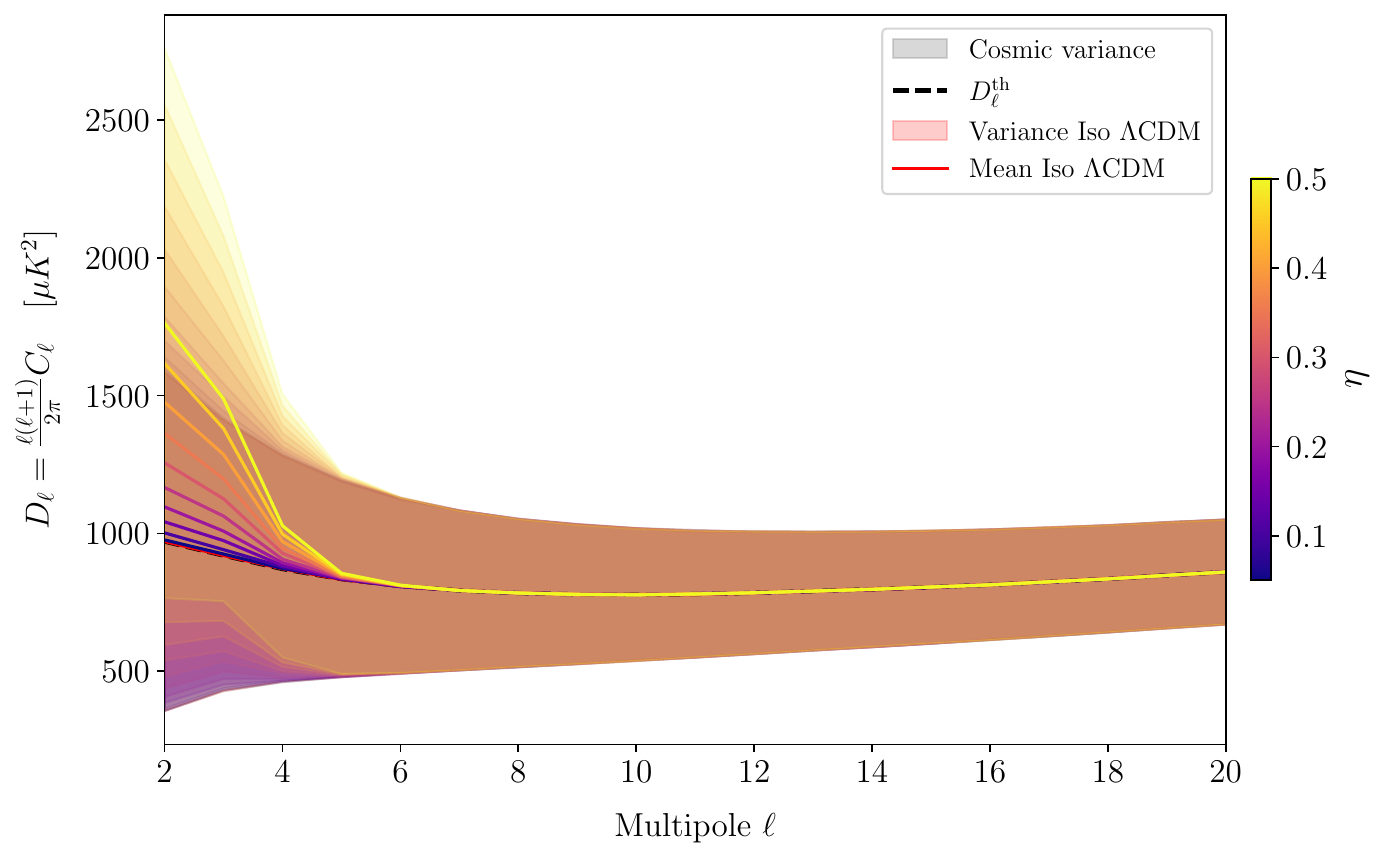}
        \caption{}
        \label{fig:bianchi_template_and_spectrum}
    \end{subfigure}

    \vspace{0.1mm}

    \begin{subfigure}[b]{0.49\textwidth}
        \centering
        \includegraphics[width=\linewidth]{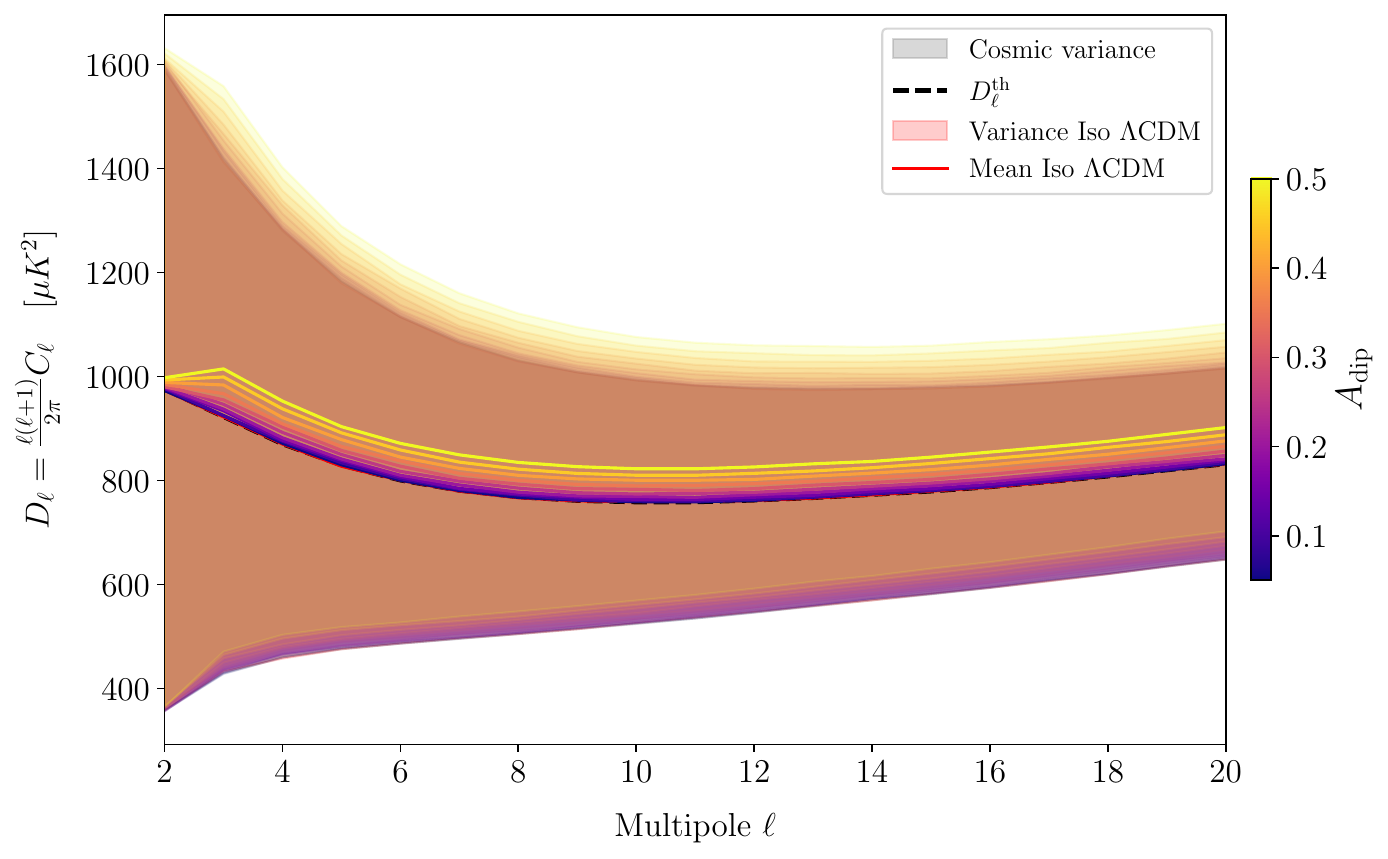}
        \caption{}
        \label{fig:dipole_and_spectrum}
    \end{subfigure}
    \hfill
    \begin{subfigure}[b]{0.49\textwidth}
        \centering
        \includegraphics[width=\linewidth]{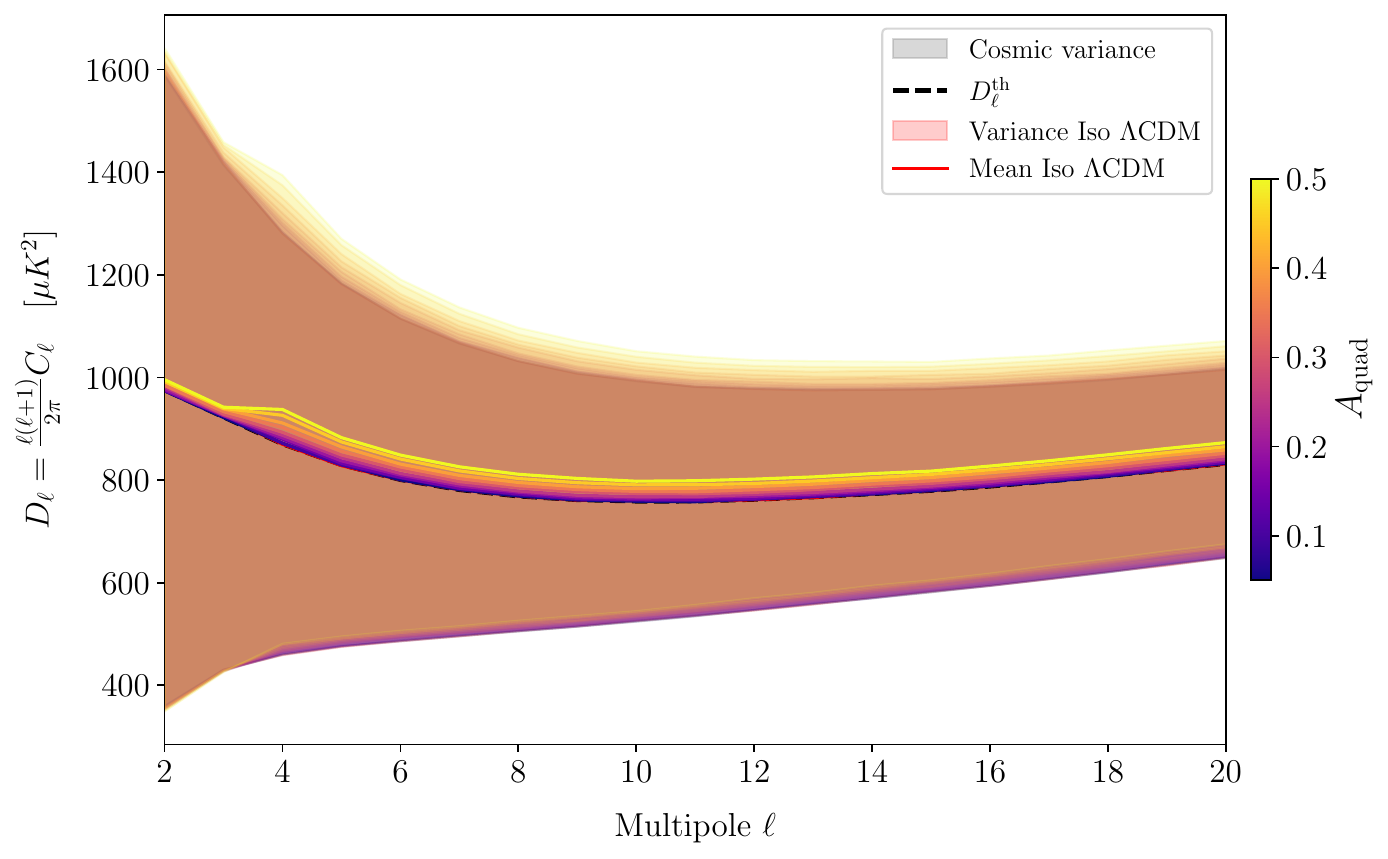}
        \caption{}
        \label{fig:quad_and_spectrum}
    \end{subfigure}

    \caption{Angular power spectrum $D_\ell = \ell(\ell+1)C_\ell / 2\pi$ of the $10^{5}$ simulations of: \textbf{(a)}~$E_1$ topology as a function of the scale, \textbf{(b)}~ Bianchi VII$_0$ with amplitudes $\eta$, \textbf{(c)}~ dipolar modulation and \textbf{(d)}~quadrupolar modulation.}
    \label{fig:powerspectrums}
\end{figure*}

We simulate independent datasets varying the characteristic size of the torus. We scan the range $L\in[0.15, 1.20]$ in steps of $\Delta L=0.05$ (measured in units of the last scattering surface diameter, $L=L_{E_{1}}/L_{\rm LSS}$). For each $L$, we generate $10^{5}$ independent maps with the corresponding covariances and power spectrum (see \cref{fig:power_spectrum_topology}). The upper limit is set at $L=1.20$ because, beyond this scale, the Kullback-Leibler (KL) divergence analysis of \citet{COMPACT:2023_IIa} shows that there is no statistical information available in a single observation to distinguish the $E_1$ topology from the non-compact trivially-connected manifold $E_{18}$.

\subsection{Bianchi VII$_0$}
\label{subsec:theory_bianchi}

Bianchi models are spatially homogeneous but anisotropic generalizations of FLRW: the expansion can proceed at different rates along different directions, and this difference is encoded in a shear tensor. We restrict ourselves to nearly-isotropic models, which reduce to the standard cosmology when the shear vanishes and can therefore be treated as a small perturbation of it. Among them we choose type VII$_0$, since its flat spatial sections make the isotropic limit the standard $\Lambda$CDM, so the background cosmology is the same as in the null hypothesis and the only difference is the shear. Its isometries combine translations with helicoidal rotations characterized by a length scale $\ell_s$, the geometric origin of the distinctive spiral patterns (see \cref{fig:maps_Bianchi}) that this universe projects onto the celestial sphere.

The five independent components of the shear tensor can be organized according to how they transform under rotations around the symmetry axis of the model, into scalar ($m=0$), vector ($m=\pm1$) and tensor ($m=\pm2$) modes, in analogy with the scalar-vector-tensor decomposition of cosmological perturbations. Only the vector and tensor ones have regular solutions \citep{Vicente:bianchi_aniloss}. In synchronous gauge, the metric perturbations of FLRW are dynamically equivalent to the shear in the long-wavelength limit \citep{Pereira:2019}, and for VII$_0$ each mode is associated with a single wavenumber, $\nu_m=m/\ell_s$. The imprint on the CMB can then be computed by integrating the contributions along the line of sight at that wavenumber \citep{vicente:aniloscode}. Unlike $\Lambda$CDM, where the sources are stochastic, here the initial conditions are classical and deterministic \citep{Vicente:bianchi_aniloss}. The physical consequence is that the signal is a fixed pattern, with a preferred axis. In the frame of the model, the vector mode only populates $|m|=1$, which couples different multipoles in a definite way.

Defining the horizon scale as $D_{H}=c/H_0$, we introduce the dimensionless parameter $x=\ell_s/D_H$, which controls the spiral morphology. We adopt $x=1.2$, favored by previous observational searches for this mode in Planck data \citep{Saadeh:2016}. To approximate numerically the flat-curvature limit characteristic of VII$_0$ $(\Omega_K\to0)$, we use a residual value $\Omega_K=10^{-6}$, which implies $\sqrt{h}=\ell_s/\ell_c=x\sqrt{|\Omega_K|}\simeq1.2\times10^{-3}$, where $\ell_c$ is the curvature radius.

Let $a_{\ell m}^{\mathrm{VII}_0}$ be the coefficients of our deterministic template, obtained numerically with \texttt{AniLoS} \citep{vicente:aniloscode, Vicente:bianchi_aniloss}. To define an amplitude that is independent of the arbitrary normalization of the initial conditions of the integrator, we compute the variance of the template over the multipole range of interest, whose square root $\sigma_{\rm VII_0}$ is its root-mean-square (rms) amplitude,
\begin{align}
    \sigma_{\rm{VII}_0}^2=\frac{1}{4\pi}\sum_{\ell=2}^{\ell_{\max}}(2\ell+1)\,C_{\ell}^{\rm{VII}_0}\,,\\
    C_{\ell}^{\rm{VII}_0}=\frac{1}{2\ell+1}\sum_{m}\left|a_{\ell m}^{\rm{VII}_0}\right|^2\,,
    \label{eq:normalization_bianchi}
\end{align}
we then normalize the spherical harmonic coefficients to obtain a purely geometric, dimensionless template with unit rms,
\begin{equation}
    b_{\ell m}^{\rm{VII}_0}=\frac{a_{\ell m}^{\rm{VII}_0}}{\sigma_{\rm{VII}_0}}\,.
    \label{eq:normalization_bianchi_alm}
\end{equation}

The final CMB map in this model is the linear superposition of an isotropic stochastic background and the deterministic anisotropic template,
\begin{equation}
    a_{\ell m}^{T}=a_{\ell m}^{\Lambda\rm CDM}+A\,b_{\ell m}^{\rm{VII}_0}\,.
    \label{eq:alm_bianchi_total}
\end{equation}
Under this convention, the parameter $A$ carries the temperature units ($\mu$K) and directly represents the rms amplitude of the Bianchi contribution. To express this signal in relative terms, we define the fraction
\begin{equation}
    \eta=\frac{A}{\sigma_{\Lambda\rm CDM}}\,,\qquad
    \sigma_{\Lambda\rm CDM}^2=\frac{1}{4\pi}\sum_{\ell=2}^{\ell_{\max}}(2\ell+1)\,C_{\ell}\,,
    \label{eq:normalizationE18_bianchi}
\end{equation}
where $\sigma_{\Lambda\rm CDM}=46.18\,\mu\mathrm{K}$.

Because the Bianchi pattern is deterministic, it does not modify the covariance of the stochastic fluctuations, as happens in the topological case, but shifts their mean. The template is normalized to a fixed amplitude before being multiplied by $A=\eta\,\sigma_{\Lambda\rm CDM}$. Consequently, $\eta$ only sets the strength of the anisotropic signal relative to the isotropic fluctuations, and quantifies how easy the signal is to detect.

To simulate the Bianchi VII$_0$ model, we obtain the deterministic spatial template of the vector mode with the \texttt{AniLoS} code. We use the vector mode as a representative case: the tensor mode would be handled identically, simply by replacing the template. This template is added linearly to independent isotropic realizations of the $\Lambda$CDM background, independent from those used for the null hypothesis. To evaluate the detectability limit of the GNN, we generate $10^{5}$ maps (see \cref{fig:maps_Bianchi} for an example) for each amplitude $\eta\in[0.05,\,1.00]$ with a gap of $\Delta\eta=0.05$ and resulting in simulations with a power spectrum shown in \cref{fig:bianchi_template_and_spectrum}.

\subsection{Dipole modulation}
\label{subsec:theory_dipole}
The dipole modulation provides a parametrization of the statistical anisotropy of the CMB, which makes the variance of the temperature fluctuations vary across the sky along a preferred direction. This mechanism was proposed in the context of the power asymmetry observed first in WMAP data \citep{Gordon:2005dipole, Prunet:2005dipole} and then Planck \citep{Planck:2016_dipole_dimensions}. The modulated temperature field is built by multiplying an isotropic $\Lambda$CDM realization by a dipole, which acts as a modulating field,
\begin{equation}
    T(\hat{\bm{n}})=T_{\rm iso}(\hat{\bm{n}})\,\big[1+A_{\mathrm{dip}}\,\hat{\bm{n}}\cdot\hat{\bm{p}}\big]\,,
    \label{eq:dipolar_modulation}
\end{equation}
where $T({\hat{\bm{n}}})$ is the observed field in a direction $\hat{\bm{n}}$, $T_{\rm iso}$ is a statistically isotropic temperature field, $A_{\mathrm{dip}}$ is a dimensionless modulation amplitude, and $\hat{\bm{p}}$ is a preferred direction.

The model produces a gradual increase in the fluctuation amplitude towards one hemisphere and a decrease toward the opposite one (see \cref{fig:maps_dipole}), so that, although the mean of the temperature field remains zero, the local variance acquires a directional dependence. In harmonic space, this dipole modulation couples the spherical harmonic coefficients of adjacent multipoles, $\ell'=\ell\pm1$, thereby introducing off-diagonal contributions to the covariance matrix and slightly modifying the angular power spectrum, as shown in \cref{fig:dipole_and_spectrum}.

From a computational standpoint, we perform the simulations by applying the dipolar modulation of \cref{eq:dipolar_modulation} to independent realizations of isotropic $\Lambda$CDM, a sample that is again independent of the sample for the null hypothesis. We evaluate the model over 10 amplitude levels in the range $A_{\mathrm{dip}}\in[0.05,0.50]$ with steps of $\Delta A_{\mathrm{dip}}=0.05$, generating $10^{5}$ maps for each amplitude. In practice, each isotropic realization $T_{\rm iso}$ is generated up to $\ell=30$ on a \texttt{HEALPix} map with $N_{\rm side}=32$, multiplied pixel by pixel by the modulating field, and decomposed back into $a_{\ell m}$, of which we keep $\ell\le20$. Since the dipolar modulation only couples each multipole $\ell$ with $\ell\pm1$, the retained coefficients receive contributions only from $\ell'\le21$, so generating the isotropic field up to $\ell=30$ ensures that the truncation does not affect them. We take the modulation axis along the polar axis, $\hat{\bm{p}}=\hat{\bm{e}}_z$, so that \cref{eq:dipolar_modulation} reduces to $T(\hat{\bm{n}})=T_{\rm iso}(\hat{\bm{n}})\,[1+A_{\mathrm{dip}}\cos\theta]$, with $\theta$ the colatitude. This choice entails no loss of generality: the graphs fed to the GNN are built only from the relative angles between multipole vectors, and are therefore invariant under rotations of the sky, so the network has no access to the orientation of the preferred direction.

\subsection{Quadrupolar modulation}
\label{subsec:theory_quadrupole}

Another modulation studied in the literature is the quadrupolar modulation, where the isotropic fluctuations are modulated by a quadrupole. Specifically, we define the modulated temperature field as
\begin{equation}
    T(\hat{\bm{n}})=T_{\rm iso}(\hat{\bm{n}})\,\left\{1+A_{{\mathrm{quad}}}\left[(\hat{\bm{n}}\cdot\hat{\bm{q}})^2-\frac{1}{3}\right]\right\}\,,
    \label{eq:quad_modulation}
\end{equation}
where $A_{{\mathrm{quad}}}$ controls the modulation amplitude and $\hat{\bm{q}}$ is the symmetry axis. Subtracting the term $1/3$ removes the angular monopole of the modulation field, since
\begin{equation}
    \left.\langle(\hat{\bm{n}}\cdot\hat{\bm{q}})^2\rangle\right|_{\mathbb{S}^2}=\frac{1}{3}\,.
    \label{eq:substraction_quadrupole}
\end{equation}
In addition, the quadrupole modulation couples harmonic modes with $\ell'=\ell,\ell\pm2$, generating a non-diagonal covariance structure and a modified power spectrum (see \cref{fig:quad_and_spectrum}). This modulation introduces an anisotropic pattern that is even under spatial inversion, $\hat{\bm{n}}\mapsto-\hat{\bm{n}}$, generating an axially symmetric variation with two equivalent polar directions and a different fluctuation amplitude in the plane perpendicular to the axis.

Analogously to the dipole case, we build the sample by applying \cref{eq:quad_modulation} to independent isotropic realizations, with the symmetry axis along the polar axis, $\hat{\bm{q}}=\hat{\bm{e}}_z$. The sampling parameters are identical to the previous case: we generate $10^5$ realizations for each of the $10$ values of the amplitude $A_{\mathrm{quad}}\in[0.05,0.50]$, in steps of $0.05$; an example is shown in \cref{fig:maps_quad}. The maps are generated and analysed as in the dipolar case ($\ell\le30$ and $N_{\rm side}=32$ before the modulation, $\ell\le20$ afterwards); here the coupling reaches $\ell'\le22$, which is still below the generation cutoff. As before, fixing the axis does not restrict the orientation of the anisotropy, to which the graphs are insensitive.

\section{Results and Discussion}
\label{sec:discussion}

For each model in \cref{sec:models}, we train an independent classifier to distinguish it from the isotropic $\Lambda$CDM model as explained in \cref{sec:methodology}. For each model, we do this procedure for different values of the free model parameter (the size $L$ for the torus ($E_{1}$), the amplitude $\eta$, $A_{\text{dip}}$ and $A_{\text{quad}}$), and report the accuracy on the held-out $20\%$ test set ($4\times10^{4}$ realizations, approximately balanced between classes). We compare two variants of the network: the baseline introduced in \cref{subsec:gnn}, where the graph contains $\ell$ (nodes) and angular distances (edges), as well as the extension of \cref{subsubsec:gnn_cls}, where we also introduce the information of the angular power spectrum, $C_{\ell}$, in the nodes features and in the pooling stage. For each model, \cref{fig:all_results} shows the accuracy of both variants (left column) and the distribution of the output probability $P(\text{model})$ of the baseline (right). The latter allows us to go beyond the accuracy, as it shows how confident the networks are on their output. The corresponding distribution of the $C_{\ell}$ variant and all confusion matrices are given in \cref{subsec:additional_class}.

\subsection{Accuracy and confidence}
\begin{figure*}
    \centering
    \begin{subfigure}[c]{0.42\textwidth}
        \centering
        \includegraphics[width=\linewidth]{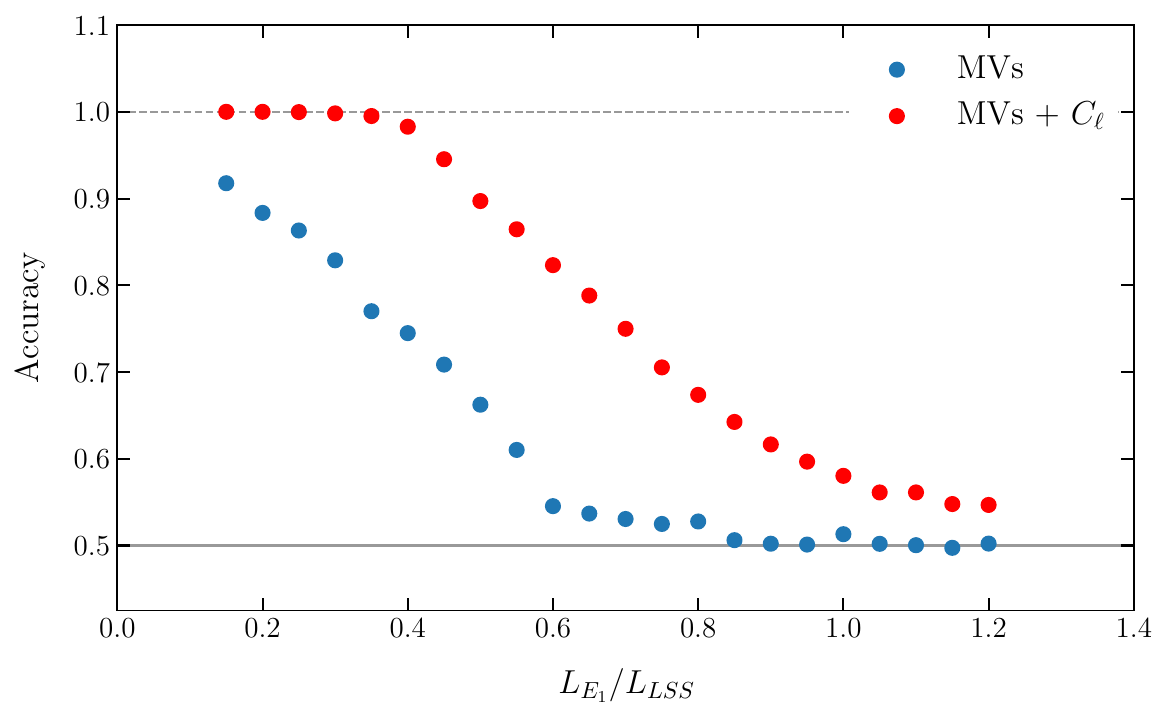}
        \caption{}
        \label{fig:topo_eff}
    \end{subfigure}
    \hspace{0.01\textwidth}
    \begin{subfigure}[c]{0.5\textwidth}
        \centering
        \includegraphics[width=\linewidth]{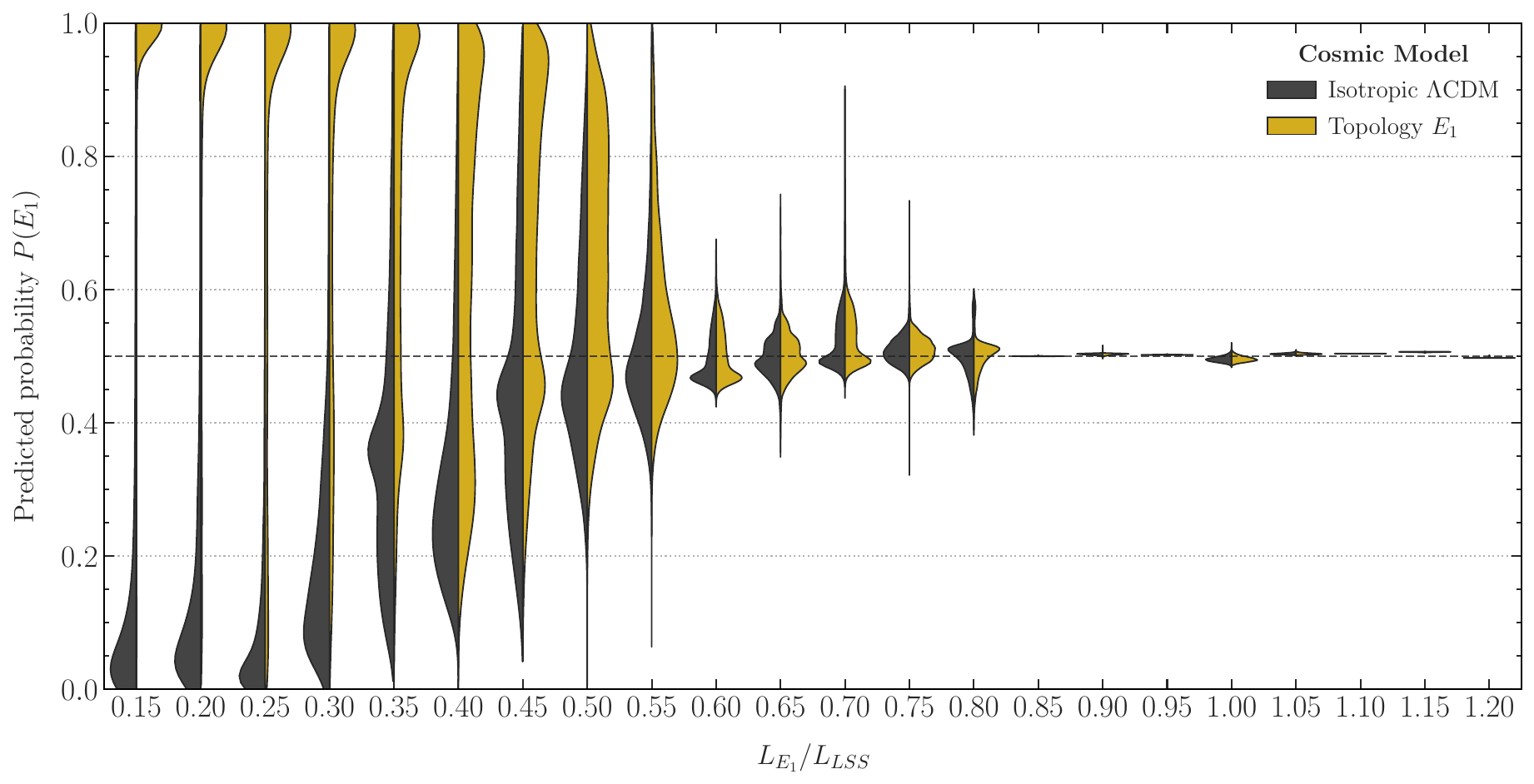}
        \caption{}
        \label{fig:topo_hist}
    \end{subfigure}
    
    \vspace{1mm}
    
    \begin{subfigure}[c]{0.42\textwidth}
        \centering
        \includegraphics[width=\linewidth]{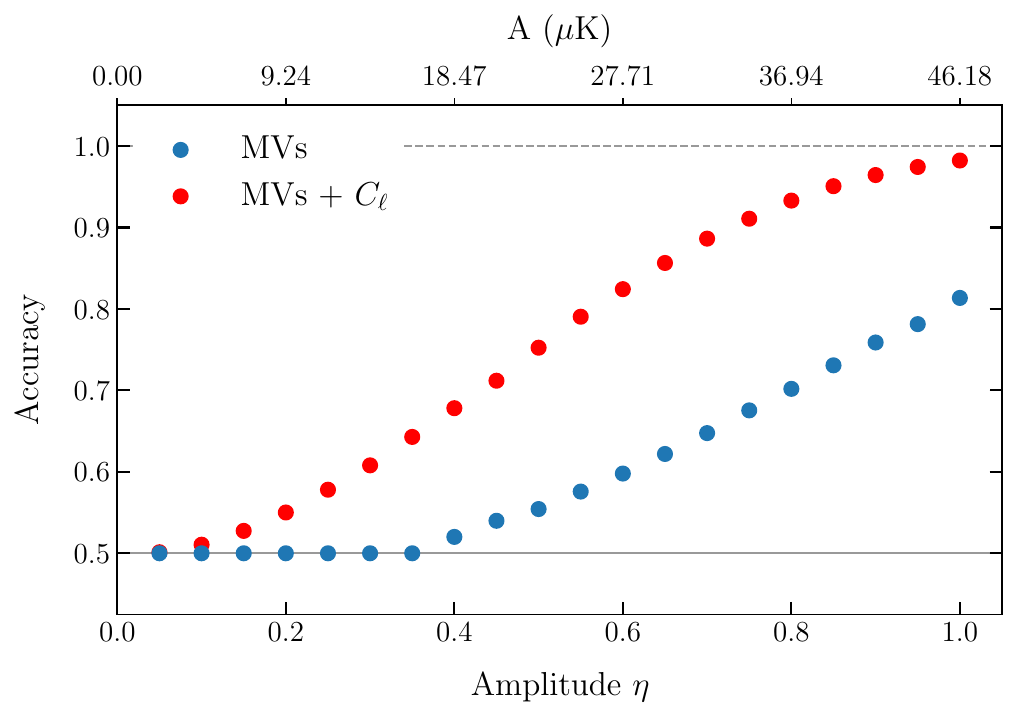}
        \caption{}
        \label{fig:bianchi_eff}
    \end{subfigure}
    \hspace{0.01\textwidth}
    \begin{subfigure}[c]{0.5\textwidth}
        \centering
        \includegraphics[width=\linewidth]{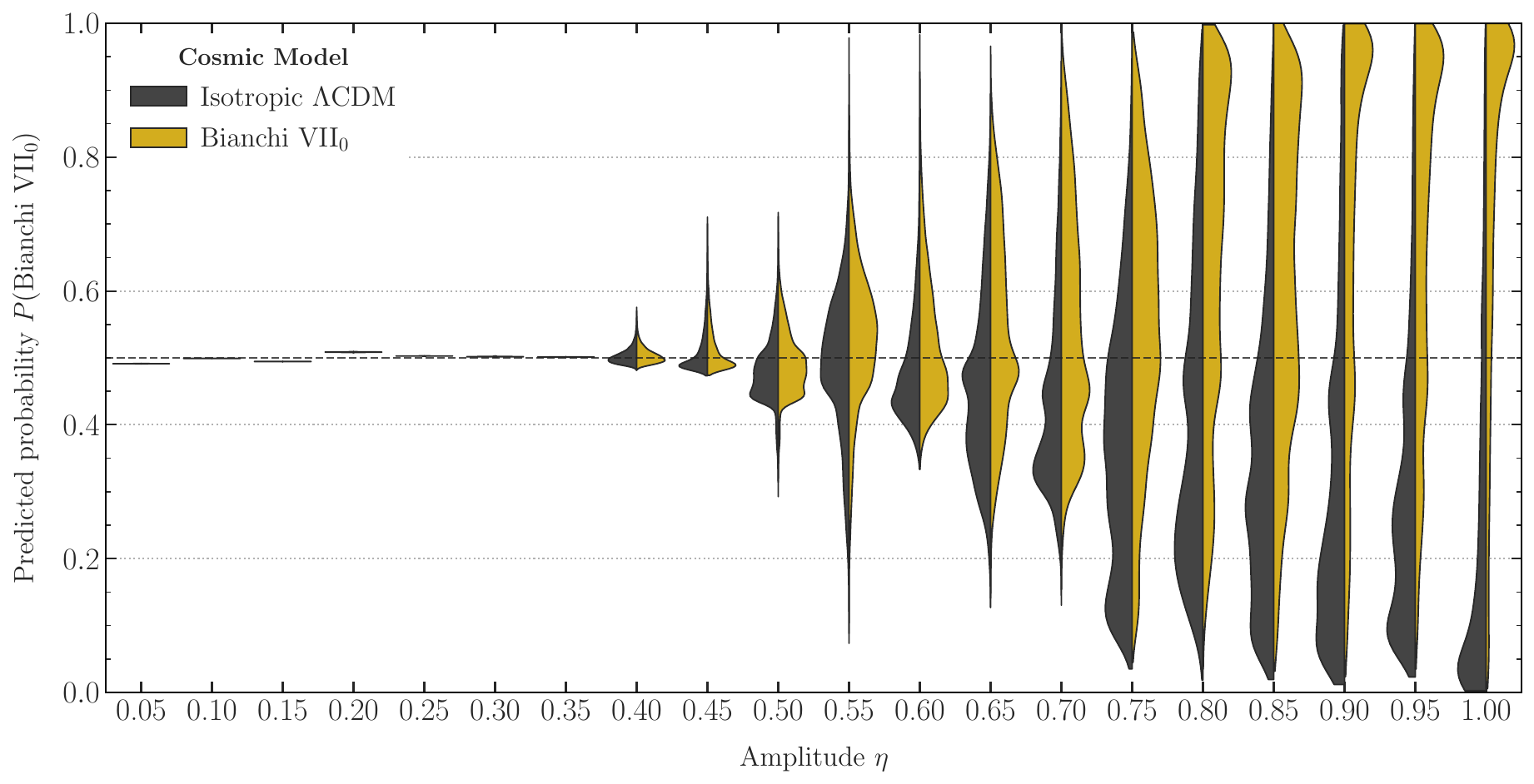}
        \caption{}
        \label{fig:bianchi_hist}
    \end{subfigure}
    
    \vspace{1mm}
    
    \begin{subfigure}[c]{0.42\textwidth}
        \centering
        \includegraphics[width=\linewidth]{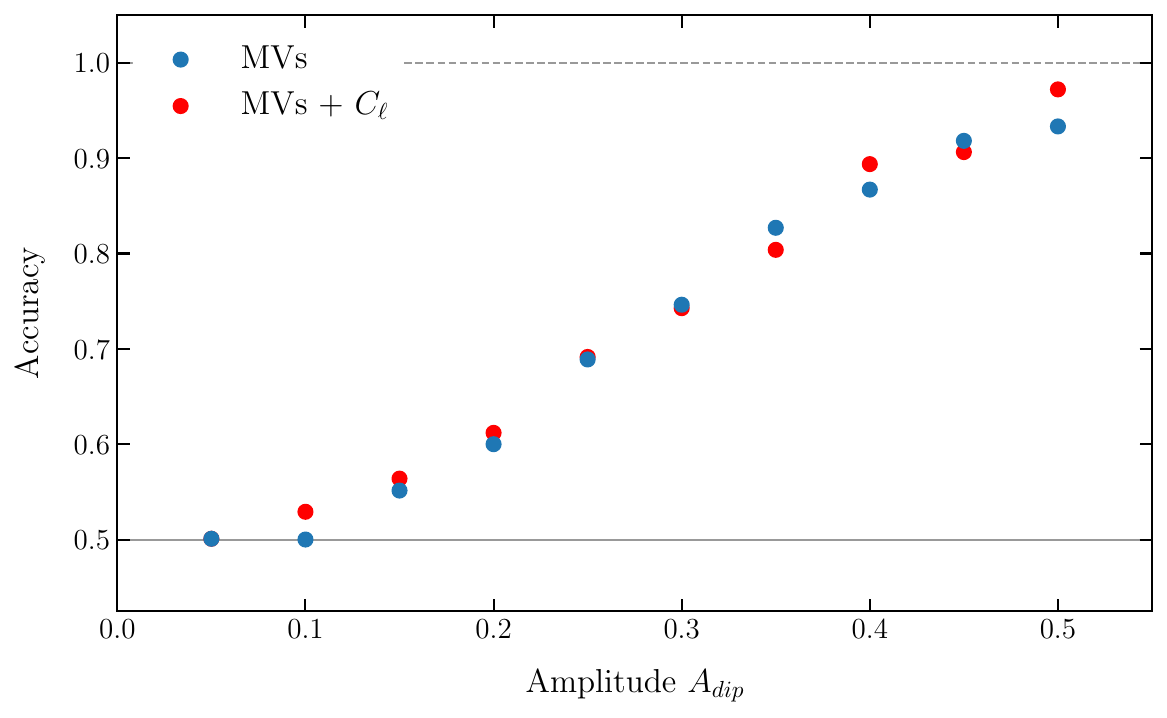}
        \caption{}
        \label{fig:dipole_eff}
    \end{subfigure}
    \hspace{0.01\textwidth}
    \begin{subfigure}[c]{0.5\textwidth}
        \centering
        \includegraphics[width=\linewidth]{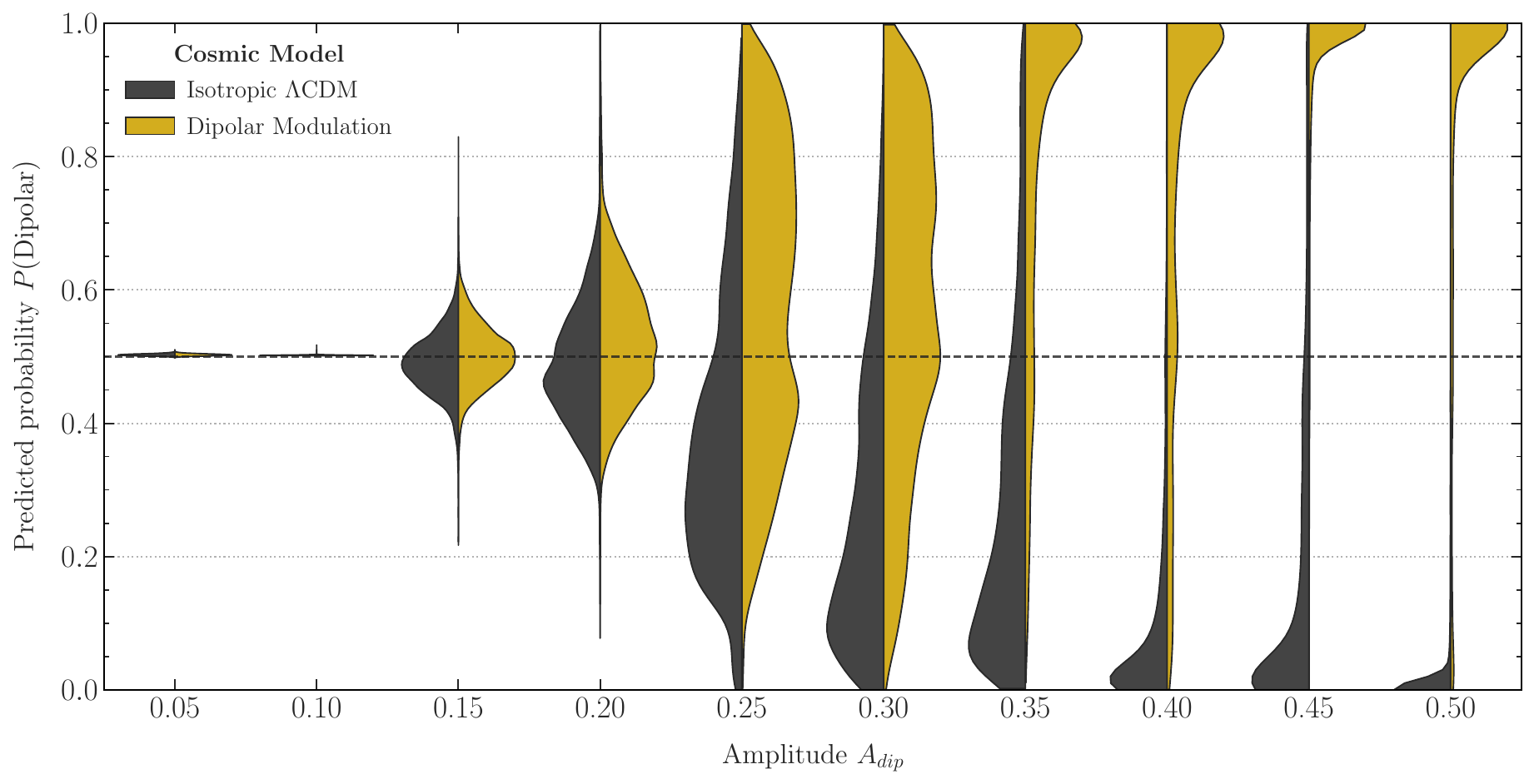}
        \caption{}
        \label{fig:dipole_hist}
    \end{subfigure}
    
    \vspace{1mm}
    
    \begin{subfigure}[c]{0.42\textwidth}
        \centering
        \includegraphics[width=\linewidth]{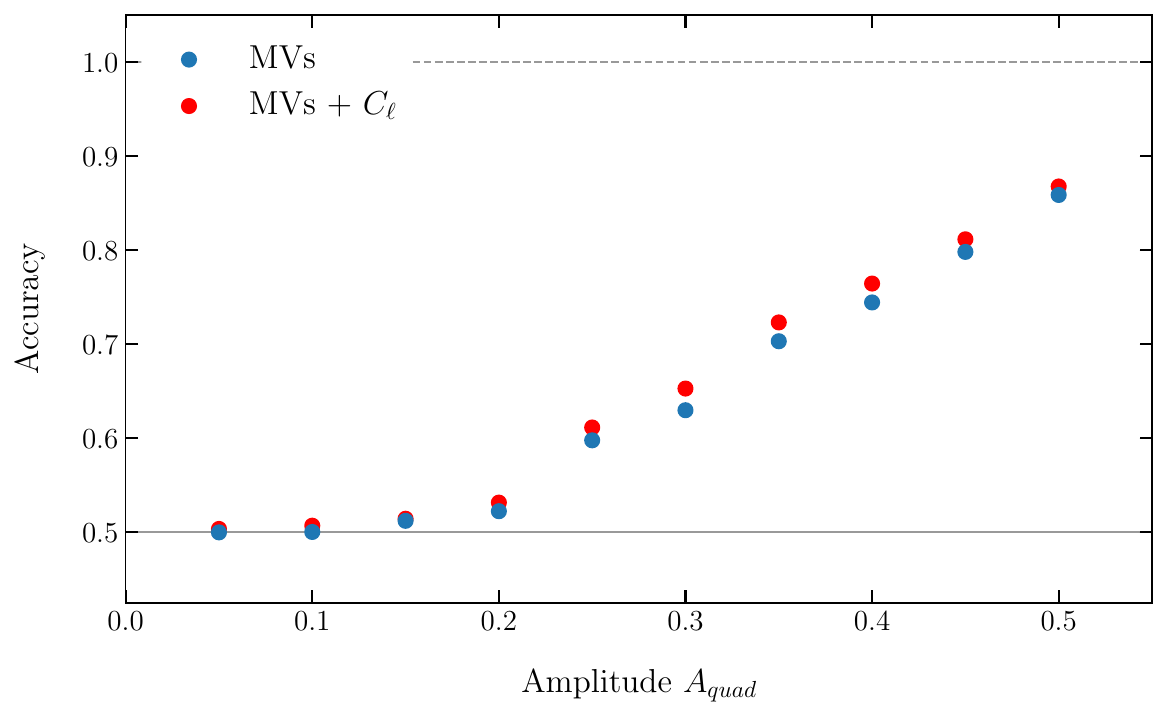}
        \caption{}
        \label{fig:quad_eff}
    \end{subfigure}
    \hspace{0.01\textwidth}
    \begin{subfigure}[c]{0.5\textwidth}
        \centering
        \includegraphics[width=\linewidth]{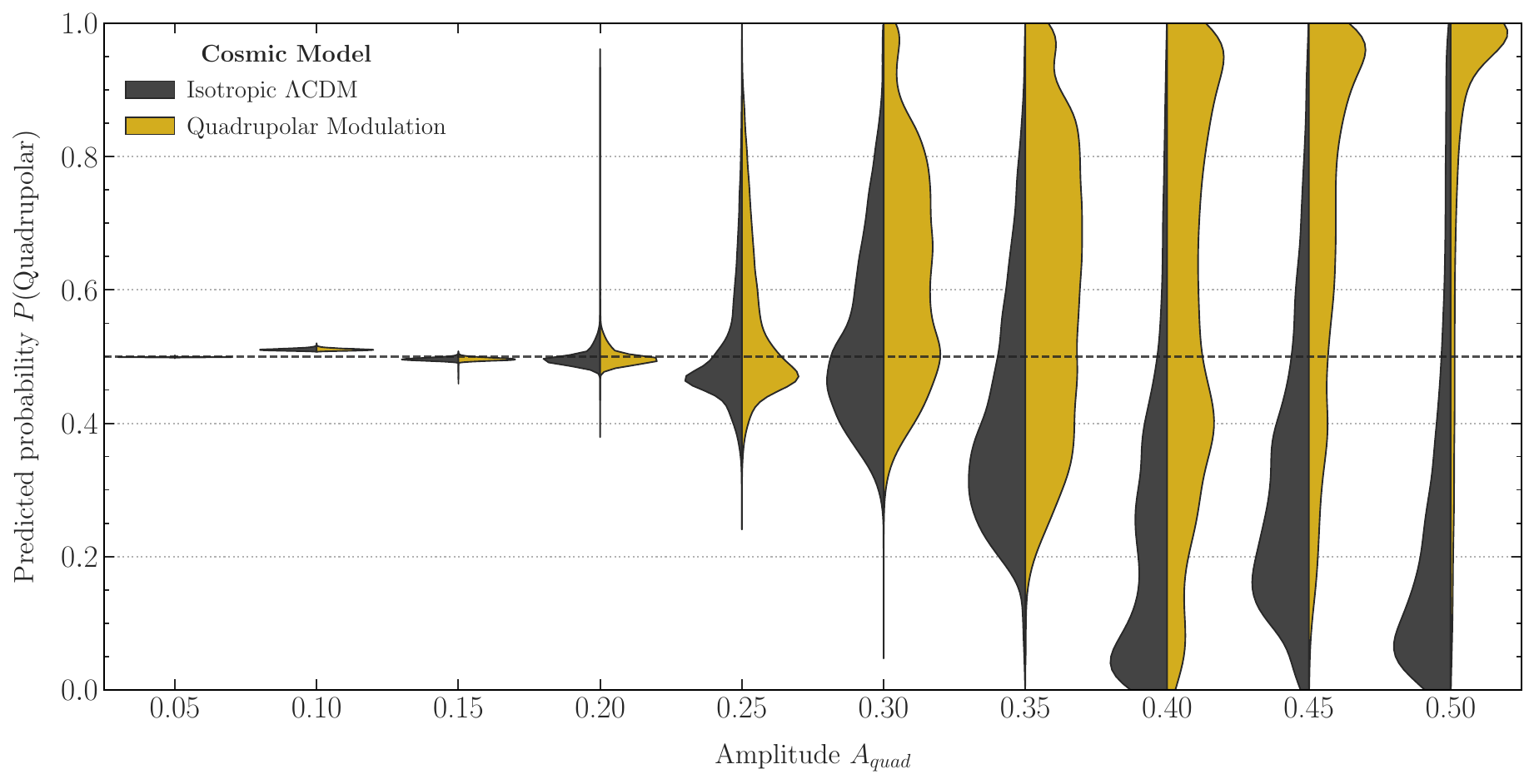}
        \caption{}
        \label{fig:quad_hist}
    \end{subfigure}

    \caption{Classification results with the \texttt{TransformerConv} architecture for each model against the isotropic $E_{18}$ background. Each row corresponds to one model: $E_1$ topology, Bianchi VII$_0$, dipolar modulation and quadrupolar modulation. Left panels (a, c, e, g): test accuracy as a function of the amplitude (or scale, for the topology) for the two architectures (blue: MVs (baseline); red: $\rm{MVs}+C_{\ell}$). Right panels (b, d, f, h): distribution of the output probability $P(\mathrm{model})$ for $E_{18}$ (grey) and the anisotropic model (yellow) test graphs.}
    \label{fig:all_results}
\end{figure*}

The proposed method is able to distinguish between isotropic and the most anisotropic tested models with a high accuracy. As expected, the accuracy decreases as the model parameters go towards the isotropic limit (see \cref{fig:all_results}, left column). For the baseline architecture, with no information about the power spectrum, the maximum $L$ of an $E_1$ topology for which we reach $70\%$ accuracy is $L=0.45$. For the other three models, the minimum value of the parameters for which we reach $70\%$ accuracy is $\eta=0.80$, $A_{\rm dip}=0.25$, and $A_{\rm quad}=0.35$. As we shall discuss in the next section, including spectral information leaves the dipole and quadrupole modulation bounds unaffected, while significantly improving the topology bound ($L=0.75$) and the Bianchi bound ($\eta=0.45$).

Another important point is that we can interpret the output of the network as a proxy for the classification confidence. As shown in \cref{fig:all_results}, right column, the cases with an accuracy close to $50\%$ tend to output a value close to $0.5$ for examples of both classes, showing a low confidence in the classification. This is a desirable property of the network, rather than always being very confident, but wrong $50\%$ of the time. As there is more and more information in the realizations, the confidence level increases accordingly. However, specific loss functions or alternative methods to calibrate this output should be used to make this connection robust.

\begin{table}[h]
  \centering
  \begin{tabular}{lcc}
    \hline
    Model & Baseline & With $C_\ell$ \\
    \hline
    $E_1$ (largest $L$) & $0.45$ & $0.75$ \\
    Bianchi VII$_0$ ($\eta$) & $0.80$ & $0.45$ \\
    Dipole ($A_{\rm dip}$) & $0.25$ & $0.25$ \\
    Quadrupole ($A_{\rm quad}$) & $0.35$ & $0.35$ \\
    \hline
  \end{tabular}
  \caption{Value of the model parameter at which the test accuracy reaches $0.7$, the largest torus size $L$ for $E_1$, and the smallest amplitude for the other models.}
  \label{tab:architec_modifications}
\end{table}

\subsection{Geometric and spectral information}
\label{sec:geo_and_cl}

In \cref{tab:architec_modifications}, we compare the effect of adding or excluding $C_{\ell}$ through the value of the model parameters at which the accuracy reaches $0.7$. The effect can also be seen in \cref{fig:all_results} (left column, blue for excluding spectral information and red when including it). The effect depends strongly on the model. The two phenomenological modulations present nearly identical curves, while the curves for the two physical models significantly increase their reach.

The baseline GNN receives a graph constructed exclusively from the relative geometry of the MVs, whereas the extended architecture also incorporates the angular power spectrum of each realization. Comparing their performances therefore provides a way to investigate the relative importance of geometric and spectral information from different anisotropic cosmologies.

As the MVs and the angular power spectrum are statistically independent under statistical isotropy (as are the MVs of different multipoles; see \cref{subsec:map2vector}), we can cleanly separate the amount of information added by each part in this case. In particular, the geometry-only baseline cannot be sensitive to the $C_\ell$ of an isotropic model, so its discriminating power comes from correlations between MVs. For models that break statistical isotropy, we have additional correlations between arbitrary MVs, as well as possible correlations between MVs and the angular power spectrum.

The different responses of the four models to the inclusion of $C_\ell$ illustrate this complementarity. In the dipolar and quadrupolar modulations, the dominant statistical signature consists of correlations between harmonic modes induced by the modulation field. Dipolar modulation couples multipoles separated by $\Delta\ell=1$, while quadrupolar modulation produces a coupling between $\Delta\ell=0,2$. For these modulations, the leading anisotropic signature arises from correlations between harmonic coefficients (equivalently, MVs) induced by the modulating field. The changes in the diagonal angular power spectrum are of second order after averaging over $m$. The additional information provided by $C_{\ell}$ is therefore expected to be comparatively limited, particularly at small modulation amplitudes, as can be seen in \cref{fig:powerspectrums}. This is consistent with our results, where including the power spectrum produces at most very modest improvements in the classification accuracy.

For the physically motivated models, $E_{1}$ topology and Bianchi VII$_0$, the situation is different. Besides breaking statistical isotropy, these phenomena also modify the angular power spectrum. For the $E_{1}$ topology, the finite fundamental domain modifies the angular power spectrum, producing a suppression of power at large angular scales and an oscillation that varies with the size of the fundamental domain, as shown in \cref{fig:power_spectrum_topology}. Including $C_{\ell}$ therefore provides additional discriminatory information that is absent from the geometric baseline, extending the range of detectable torus sizes from $L\simeq0.45$ to $L\simeq0.75$ for an accuracy of $0.7$. Nevertheless, as $L$ increases, the power spectrum progressively approaches that of the isotropic $E_{18}$ model, and the differences become increasingly difficult to distinguish from cosmic variance. Consequently, the additional spectral information becomes less discriminant, explaining why the improvement obtained with the extended architecture diminishes as the topology approaches the isotropic limit.

This decreasing sensitivity is consistent with previous investigations of the statistical detectability of cosmic topology. The analysis of \citet{COMPACT:2023_IIa}, based on the Kullback-Leibler (KL) divergence, identified a characteristic scale of $L\sim1.2$, beyond which the topological correlation signal becomes difficult to distinguish from cosmic variance, with a fixed known orientation and including the information of the angular power spectrum. More recently, \citet{COMPACT:2026_KL} went beyond this approach by studying the distribution of the likelihood ratio. Their likelihood-ratio analysis illustrates the difficulty of detecting a topological signal already at $L=1.1$. Although these results cannot be directly compared with our classification accuracies, they provide a useful best-case-scenario context for the decreasing sensitivity of our networks as the topology approaches the isotropic limit.

A similar result is observed in the Bianchi VII$_0$ cosmological model, albeit with a different physical origin. The deterministic Bianchi template shifts the mean of the harmonic coefficients rather than changing the covariance of the stochastic background, which modifies the MV configurations. With $C_{\ell}$ included, the amplitude required to reach an accuracy of $0.7$ decreases from $\eta\simeq0.80$ to $\eta\simeq0.45$. This suggests that spectral information is particularly valuable for identifying the deterministic signal. However, our present comparison cannot establish whether this is due to the power spectrum itself or to its combination with the MV geometry.

Taken together, these results show that the geometric information alone is sufficient to detect departures from isotropy, while including the angular power spectrum information can substantially improve the sensitivity when the model justifies it. Even for these models, both architectures are useful, as it is important to check that the information from the anisotropy and the information from the angular power spectrum are compatible.

\subsection{Scope and limitations}
\label{subsec:scope_limitations}

A fundamental feature of the proposed method is that its invariance under global rotations is built into the graph representation, rather than learned from rotated examples. Since the edges depend on absolute scalar products between headless MVs, their attributes are unchanged under a common isometric transformation of all vectors (rotations or reflections). The GNN therefore does not need to identify a preferred coordinate system or learn to recognize the same configuration at different orientations.

However, rotational invariance should not be confused with universal sensitivity to statistical anisotropy. Each classifier is trained to distinguish a specific anisotropic model, at a given parameter value, from the isotropic $\Lambda$CDM hypothesis. Its performance cannot be assumed to generalize to other anisotropic mechanisms or parameter values without previous training and testing.

The present analysis also relies on idealized simulations. We consider full-sky temperature realizations restricted to $\ell\leq20$, without instrumental noise, foreground residuals or incomplete sky coverage. These effects may alter the recovered harmonic coefficients and, consequently, the MV configurations and graph properties. Our proposed algorithm is agnostic to these effects and they can be included in the training realizations of both models under a specific prescription for these ingredients, such as the mask, noise, and residuals from Planck temperature maps.

The graph construction itself involves a compression of the available information. The geometry-only representation discards the multipole amplitudes, and with them the information carried by the angular power spectrum $C_\ell$. The $k$-NN connectivity, in contrast, retains only a subset of the pairwise angular separations, but this does not by itself remove information about the configuration of the vectors; it only makes it harder for the network to access, since each node only aggregates information from its $k$-NN neighbourhood, whose extent is set by the number of message-passing layers. The resulting classification accuracies should therefore be interpreted as the performance of the chosen representation and architecture, rather than a fundamental limit on the detectability of the corresponding cosmological models.

Finally, we note that dedicated statistical estimators can yield stronger bounds in the parameters of these models. For example, the dipolar modulation amplitude reported by Planck, $A_{\rm dip}=0.066\pm0.021$ \citep{Planck:2016_dipole_dimensions}, lies in the region where our classifier performs close to chance level. However, algorithms such as aGNNostic could in principle generalize more easily and potentially be more robust than methods tailored to a specific model.

\section{Conclusions}
\label{sec:conclusions}

In this work, we have developed a general framework for detecting statistical anisotropy in the cosmic microwave background (CMB) using multipole vectors (MVs) and graph neural networks (GNNs). By representing the relative geometry of the MVs through their angular separations, we construct graphs that are invariant under global rotations and reflections of the sky. This allows the network to identify anisotropic signatures without requiring knowledge of their preferred orientation. An important advantage of the approach is that the same graph construction and neural-network architecture can be applied to different cosmological models without modification. We have demonstrated this versatility by considering four physically distinct scenarios: the $E_1$ topology, Bianchi VII$_0$, and dipolar and quadrupolar modulations.

Our results show that the geometric information encoded in the MVs is sufficient to distinguish each of these anisotropic models from the statistically isotropic $\Lambda$CDM hypothesis when the corresponding signal is sufficiently strong. The classification accuracy varies systematically with the strength of the anisotropy, allowing us to characterize the sensitivity of the method for each scenario. The GNN detects the large angle correlations introduced by the different models despite receiving no information about their absolute orientation, demonstrating the usefulness of the relative geometry of MVs as a representation for identifying departures from statistical isotropy.

We have also investigated the effect of explicitly incorporating the angular power spectrum $C_\ell$, which is not retained by the MV directions alone. The improvement depends strongly on the physical mechanism responsible for the anisotropy. While dipolar and quadrupolar modulations show only modest gains, the inclusion of spectral information substantially improves the classification of $E_1$ and Bianchi VII$_0$. In particular, the largest torus size at which the accuracy reaches $0.7$ increases from $L\simeq0.45$ to $L\simeq0.75$, while the corresponding Bianchi amplitude decreases from $\eta\simeq0.80$ to $\eta\simeq0.45$. These results highlight the complementary roles of geometric and spectral information in distinguishing cosmological models, and show that their relative importance depends on the nature of the anisotropic signal.

Although our analysis is restricted to idealized, full-sky temperature realizations at $\ell\leq20$, the proposed framework provides a starting point for more general investigations. Future developments could include realistic observational effects, CMB polarization and additional anisotropic cosmologies. Training a single network across different models and parameter values would also allow us to explore its ability to recognize anisotropy beyond the specific hypotheses considered here. Finally, calibrating a GNN-based detection statistic against independent $\Lambda$CDM simulations could provide a route towards assigning statistical significance to observed configurations and applying the method to real CMB data. In this sense, the combination of multipole-vector geometry and graph neural networks offers a complementary approach to conventional harmonic-space analyses of statistical isotropy.

\begin{acknowledgements}
The authors thank Thiago S. Pereira and Juan García-Bellido for useful discussions and comments, as well as the COMPACT Collaboration for their publicly released code and assistance. J.C.D. thanks Andrius Tamosiunas for useful discussions in the early stages of the project. Some of the results in this paper have been derived using the healpy and HEALPix package. This work is partially supported by the Spanish Research Agency (Agencia Estatal de Investigación) through the Grant IFT Centro de Excelencia Severo Ochoa No. CEX2020-001007-S, funded by MCIN/AEI/10.13039/501100011033. 
J.C.D. is supported by the Spanish Research Agency (Agencia Estatal de Investigaci\'on), the Ministerio de Ciencia, Innovaci\'on y Universidades, and the European Social Funds through grant JDC2023-052152-I, as part of the Juan de la Cierva program. Numerical calculations have been performed on the Hydra cluster at IFT. We acknowledge HPC support by Emilio Ambite, staff hired under the Generation D initiative, promoted by Red.es, an organisation attached to the Spanish Ministry for Digital Transformation and the Civil Service, for the attraction and retention of talent through grants and training contracts, financed by the Recovery, Transformation and Resilience Plan through the European Union’s Next Generation funds.
\end{acknowledgements}

\bibliographystyle{aa}
\bibliography{biblio}

\clearpage

\appendix
\numberwithin{equation}{section}
\nolinenumbers

\section{Additional results}
\label{sec:appendix}

\subsection{Simulations}
\label{subsec:appen_simulation}

\begin{figure}[!t]
\captionsetup{skip=1pt}
\centering
    \begin{subfigure}{\linewidth}
        \centering
        \includegraphics[width=0.7\linewidth]{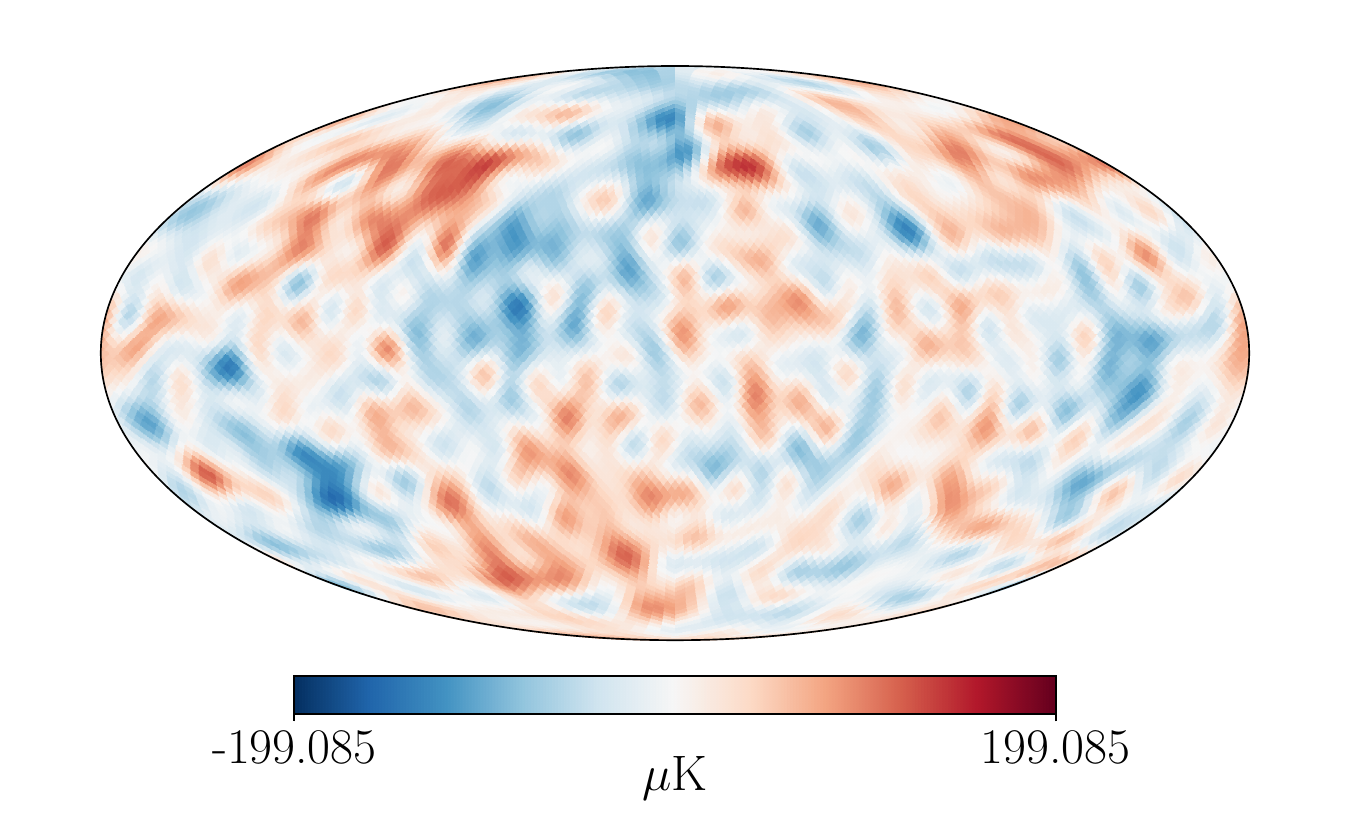}
        \caption{Isotropic $\Lambda$CDM ($E_{18}$)}\label{fig:maps_E18}
    \end{subfigure}\\[-1pt]
    \begin{subfigure}{\linewidth}
        \centering
        \includegraphics[width=0.7\linewidth]{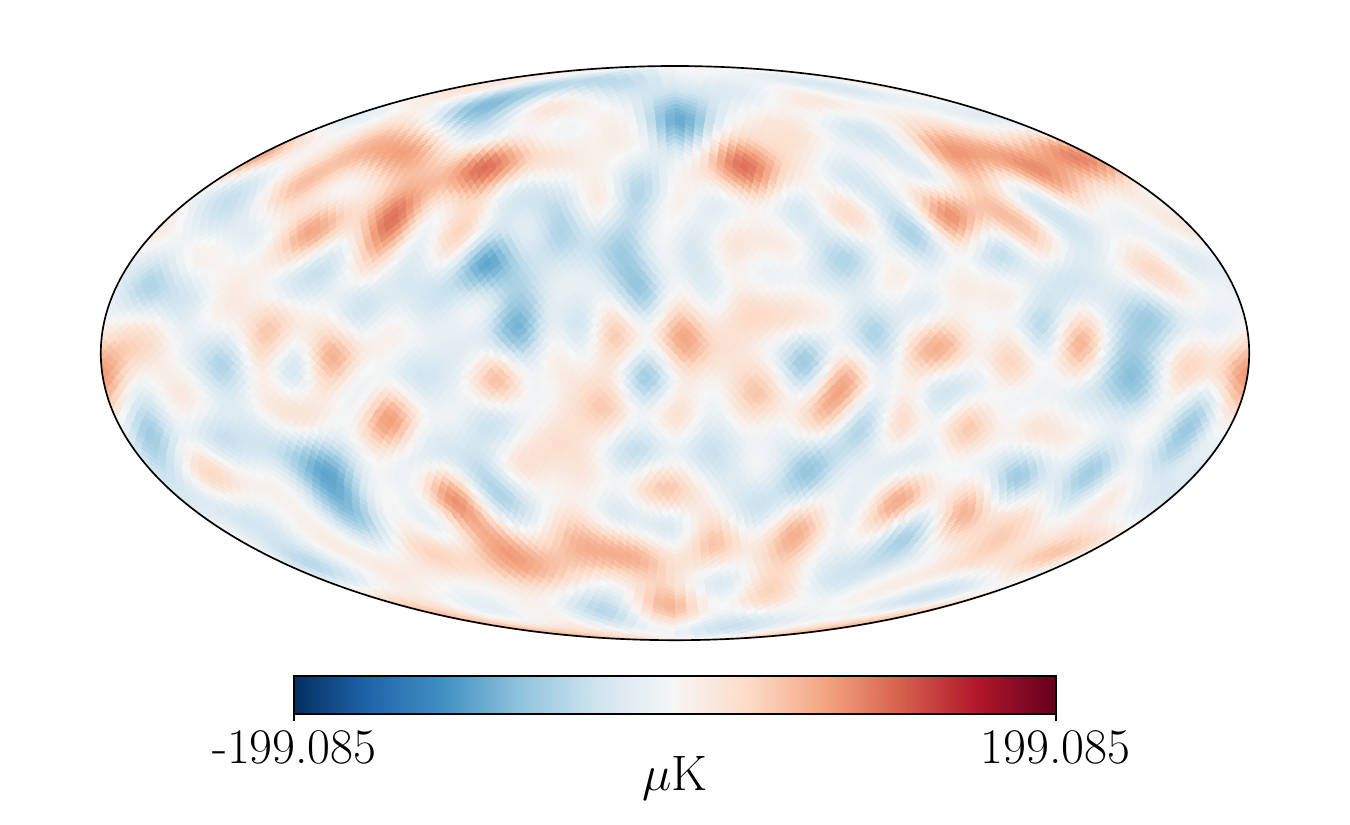}
        \caption{$E_1$ torus, $L=0.40$}\label{fig:maps_E1}
    \end{subfigure}\\[-1pt]
    \begin{subfigure}{\linewidth}
        \centering
        \includegraphics[width=0.7\linewidth]{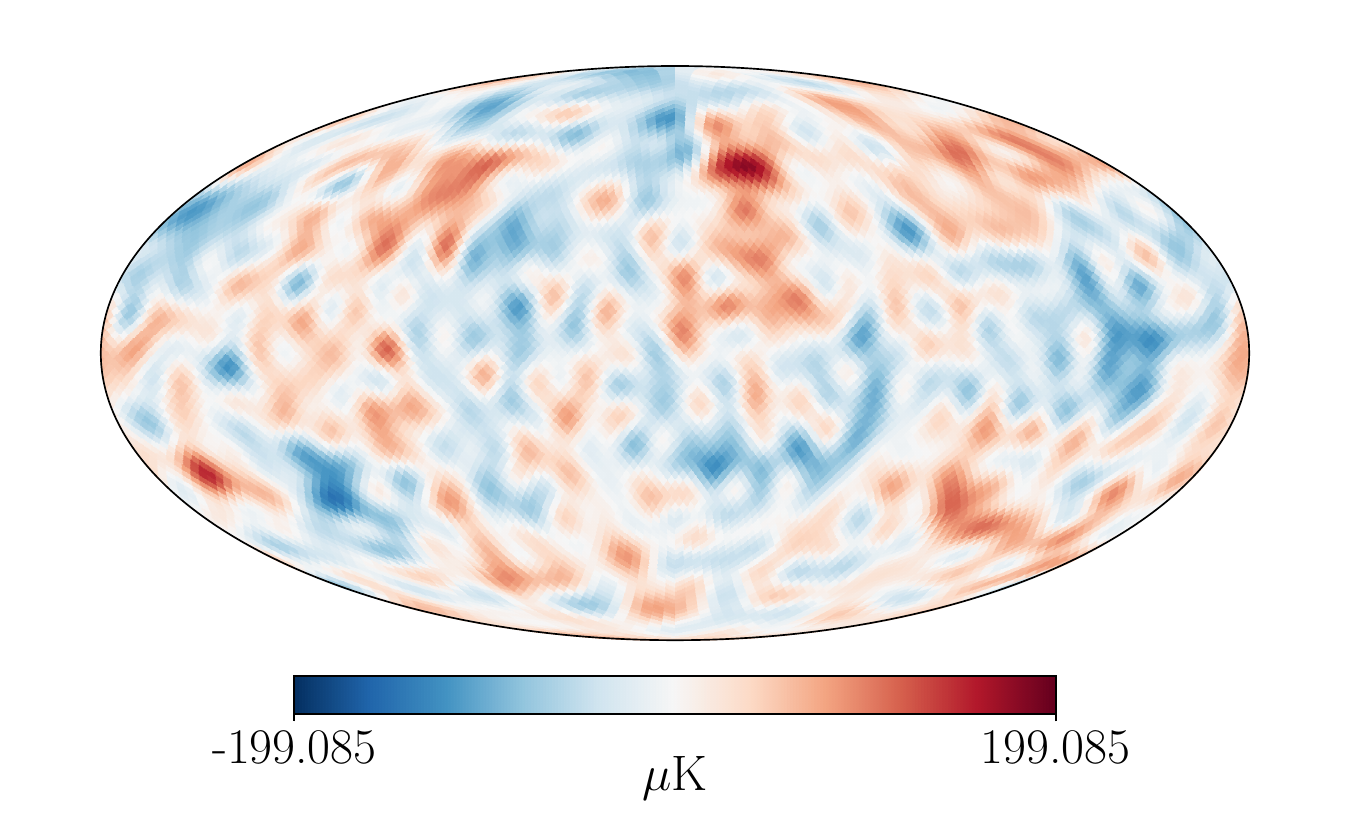}
        \caption{Bianchi VII$_0$, $\eta=0.5$}\label{fig:maps_Bianchi}
    \end{subfigure}\\[-1pt]
    \begin{subfigure}{\linewidth}
        \centering
        \includegraphics[width=0.7\linewidth]{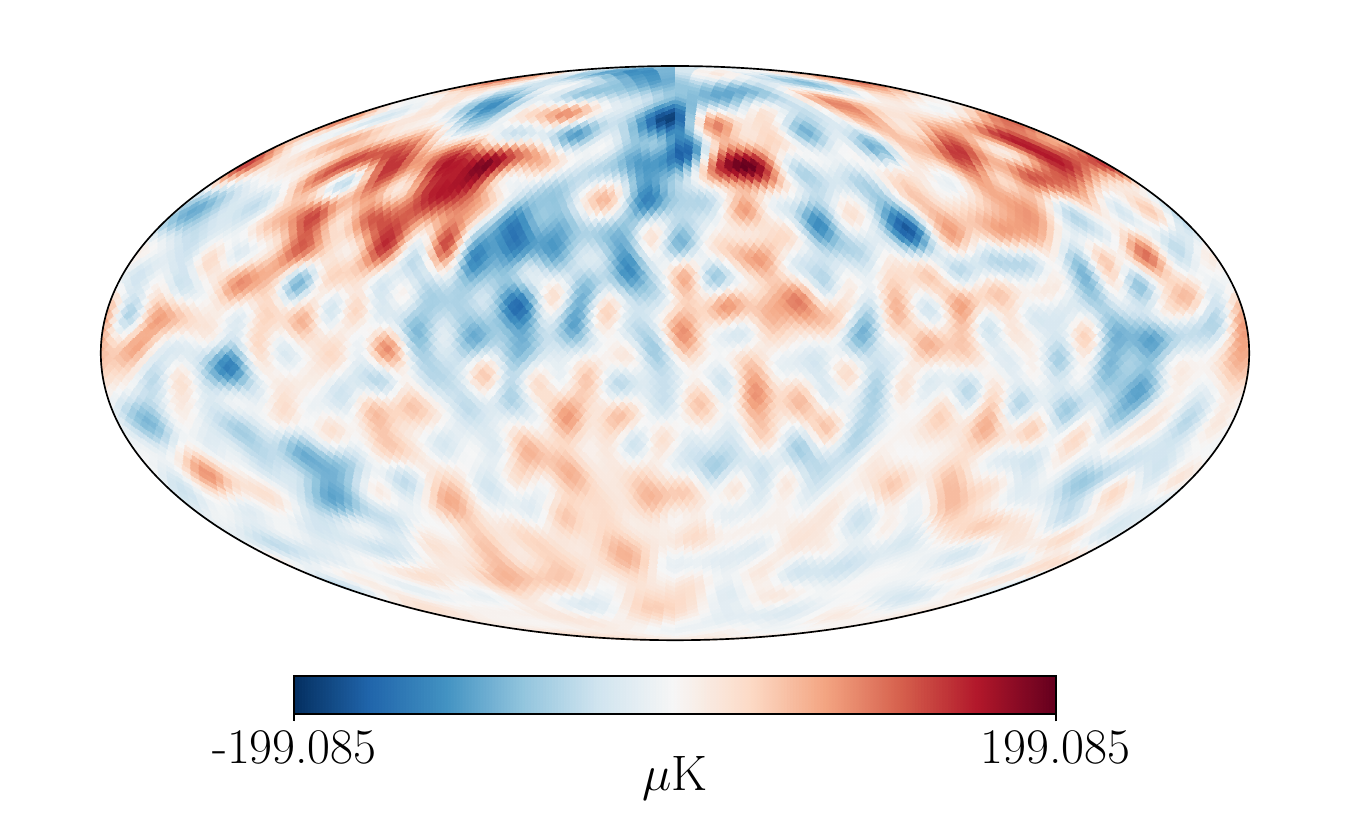}
        \caption{Dipolar modulation, $A_{\rm dip}=0.5$}\label{fig:maps_dipole}
    \end{subfigure}\\[-1pt]
    \begin{subfigure}{\linewidth}
        \centering
        \includegraphics[width=0.7\linewidth]{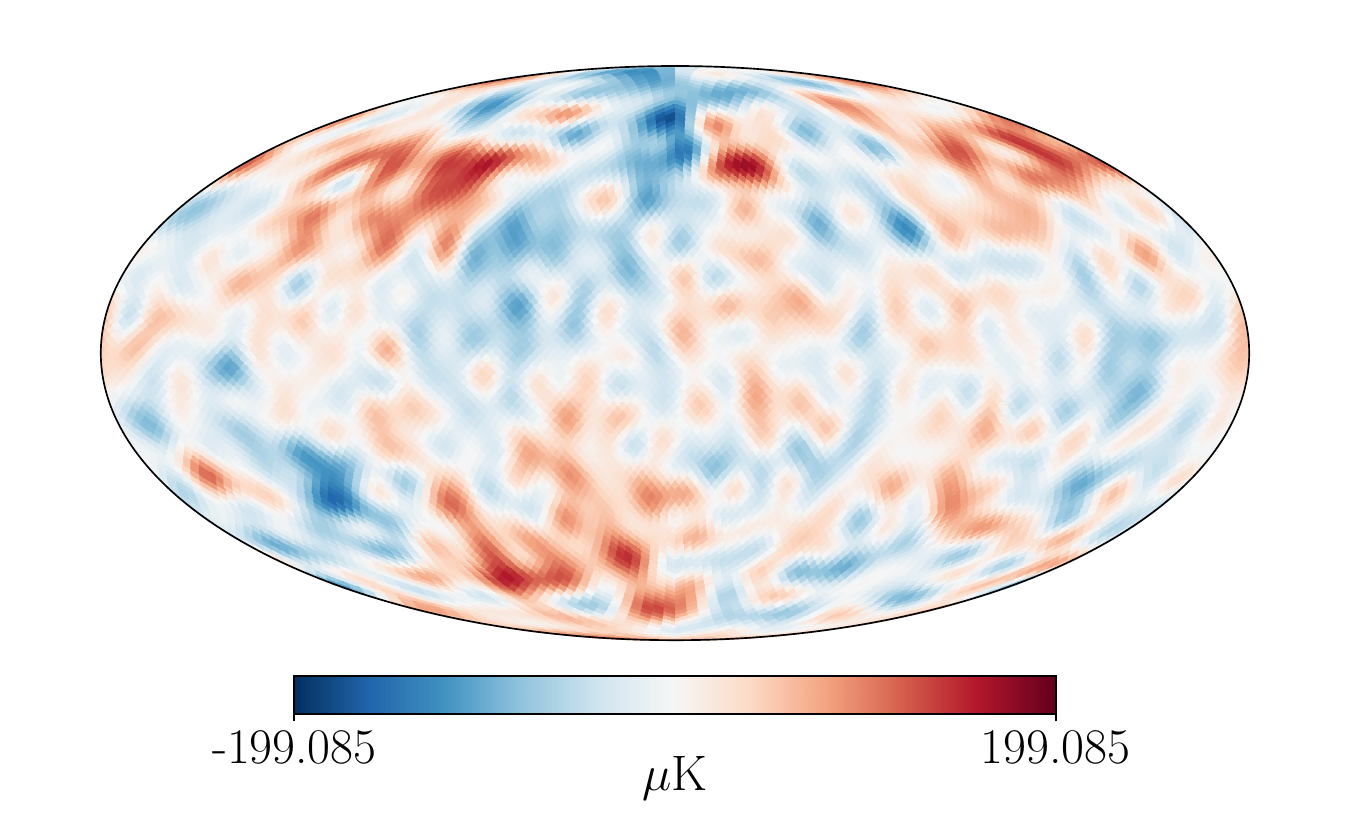}
        \caption{Quadrupolar modulation, $A_{\rm quad}=0.5$}\label{fig:maps_quad}
    \end{subfigure}
    \vspace{1pt}
    \caption{Example CMB temperature maps in $\mu$K, all on the same colour scale. Panel (b) is generated with the same random numbers as (a), and panels (c)--(e) are built directly from the realization in (a).}
    \label{fig:cmb_maps}
\end{figure}

\cref{fig:cmb_maps} shows one example map of each model, all on the same colour scale and in $\mu$K, to give a visual idea of the signals the GNN has to detect. The maps are only illustrative: the network never sees them, only the graphs built from their multipole vectors (see \cref{subsec:map2vector}).

\emph{Isotropic $\Lambda$CDM.} Panel~(a) is a single Gaussian realization of the Planck 2018 $C_{\ell}$ and is the reference for the four panels that follow.

\emph{$E_{1}$ torus.} Panel~(b) is a realization of the cubic torus with $L=0.40\,L_{\rm LSS}$ generated with the same underlying random numbers as (a) using Common Random Numbers, so the two maps are not independent and differ through the covariance matrix (see \cref{fig:cov_matrices}), not through sample variance.

\emph{Bianchi VII$_0$.} Panel~(c) is (a) plus the vector-mode template with $\eta=0.5$ (\cref{eq:alm_bianchi_total}), its spiral pattern is visible over the stochastic fluctuations.

\emph{Modulations.} Panels~(d) and~(e) are (a) multiplied by the dipolar and quadrupolar fields of \cref{eq:dipolar_modulation,eq:quad_modulation} with $A=0.5$ and axis $\hat{\bm e}_z$.

\cref{tab:sim_params} summarizes the simulations grids.

\begin{table}[H]
    \centering
    \renewcommand{\arraystretch}{1.35}
    \resizebox{\columnwidth}{!}{%
    \begin{tabular}{llccc}
    \hline
    Model & Parameter & Range & Step & Values \\
    \hline
    $E_1$ torus & $L/L_{\rm LSS}$ & $[0.15,\,1.20]$ & $0.05$ & $22$ \\
    Bianchi VII$_0$ (vector) & $\eta=A/\sigma_{\Lambda{\rm CDM}}$ & $[0.05,\,1.00]$ & $0.05$ & $20$ \\
    Dipolar modulation & $A_{\rm dip}$ & $[0.05,\,0.50]$ & $0.05$ & $10$ \\
    Quadrupolar modulation & $A_{\rm quad}$ & $[0.05,\,0.50]$ & $0.05$ & $10$ \\
    \hline
    \end{tabular}}
    \caption{Simulation grids. In every case $\ell_{\min}=2$, $\ell_{\max}=20$ and $10^{5}$ maps per class and per parameter value.}
    \label{tab:sim_params}
\end{table}

\begin{figure*}[!t]
    \centering
    \begin{subfigure}[b]{0.48\textwidth}
        \centering
        \includegraphics[width=\textwidth]{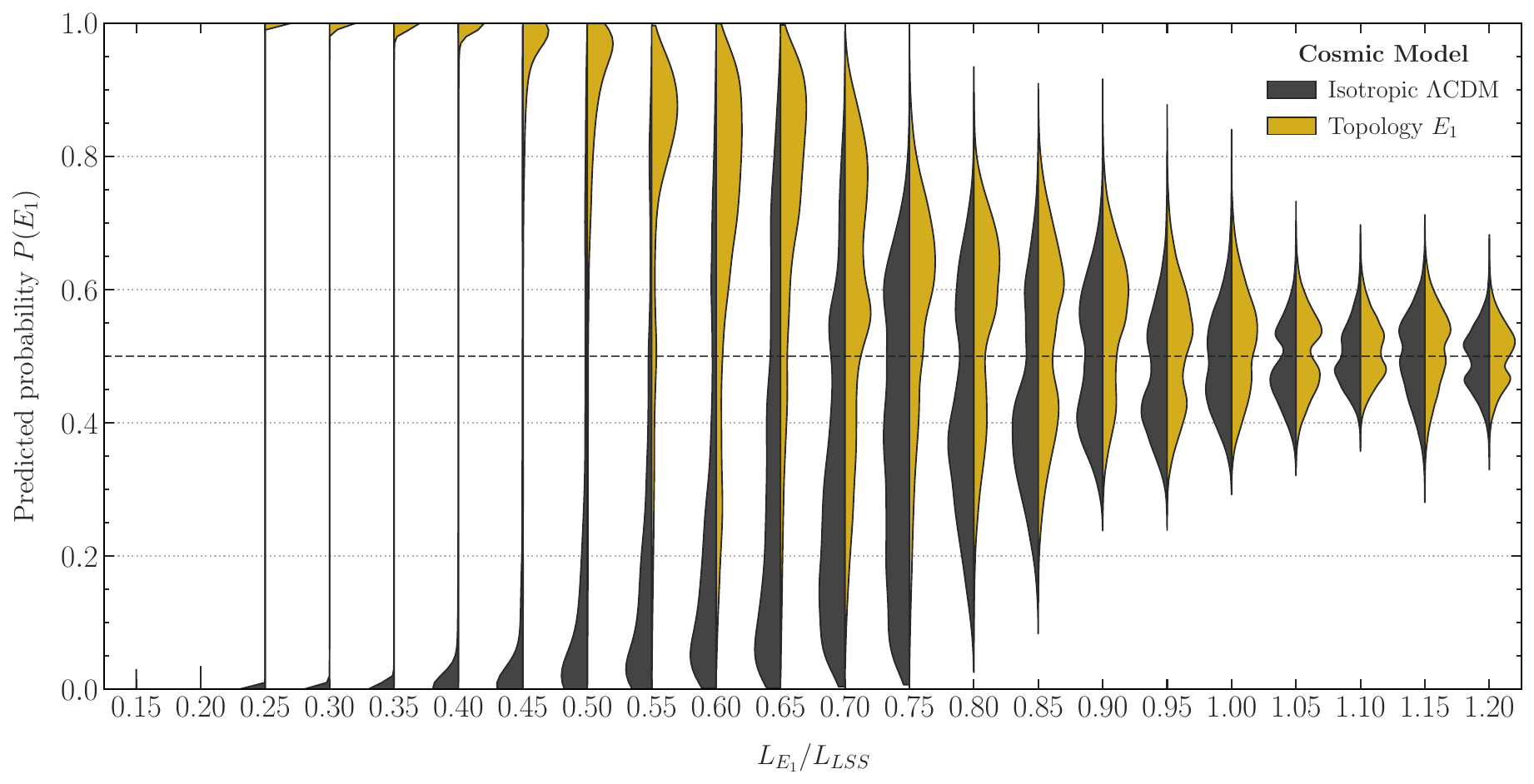}
        \caption{Topology $E_1$}
        \label{fig:2x2_a}
    \end{subfigure}
    \hfill
    \begin{subfigure}[b]{0.48\textwidth}
        \centering
        \includegraphics[width=\textwidth]{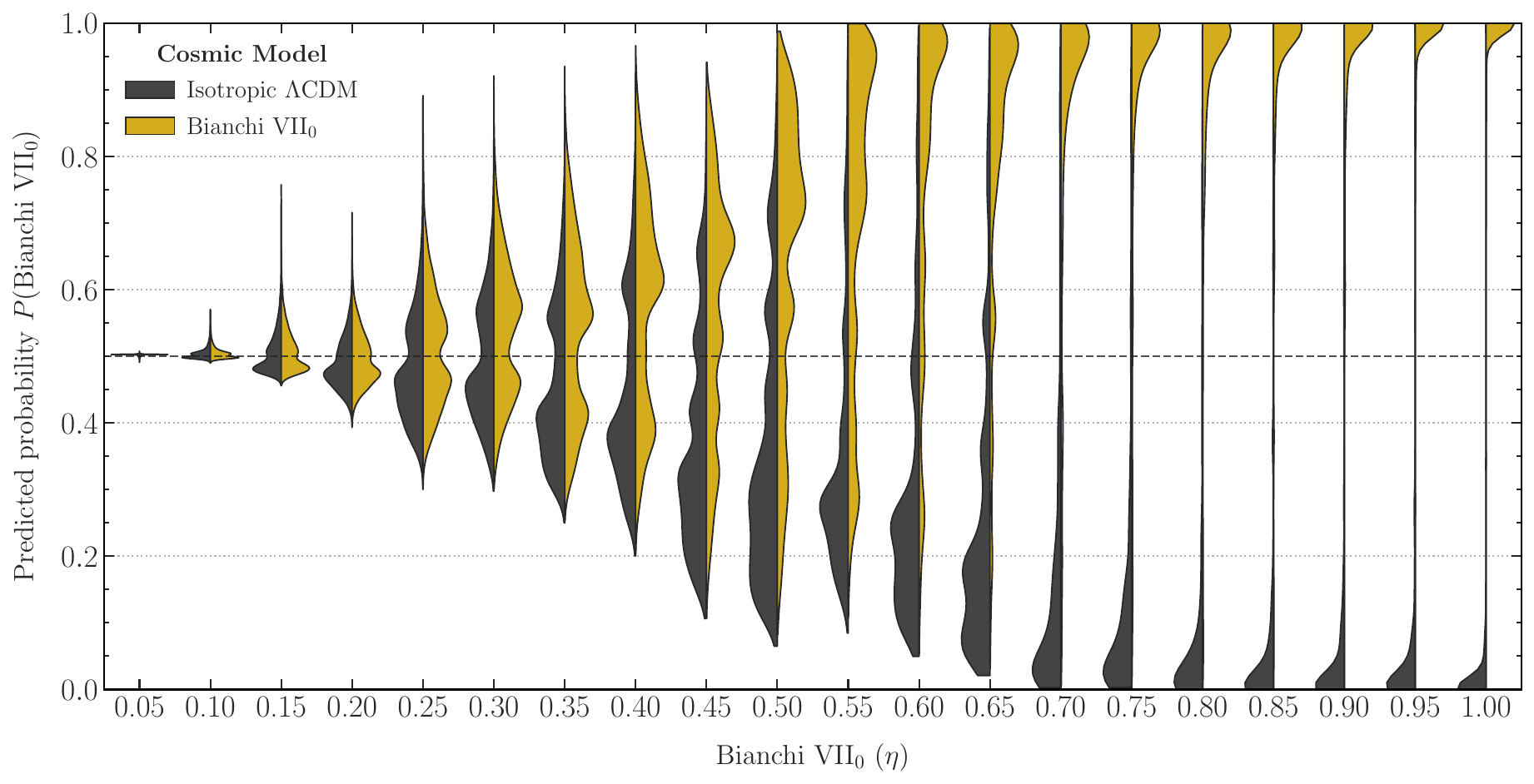}
        \caption{Bianchi VII$_0$}
        \label{fig:2x2_b}
    \end{subfigure}

    \vspace{0.6cm}

    \begin{subfigure}[b]{0.48\textwidth}
        \centering
        \includegraphics[width=\textwidth]{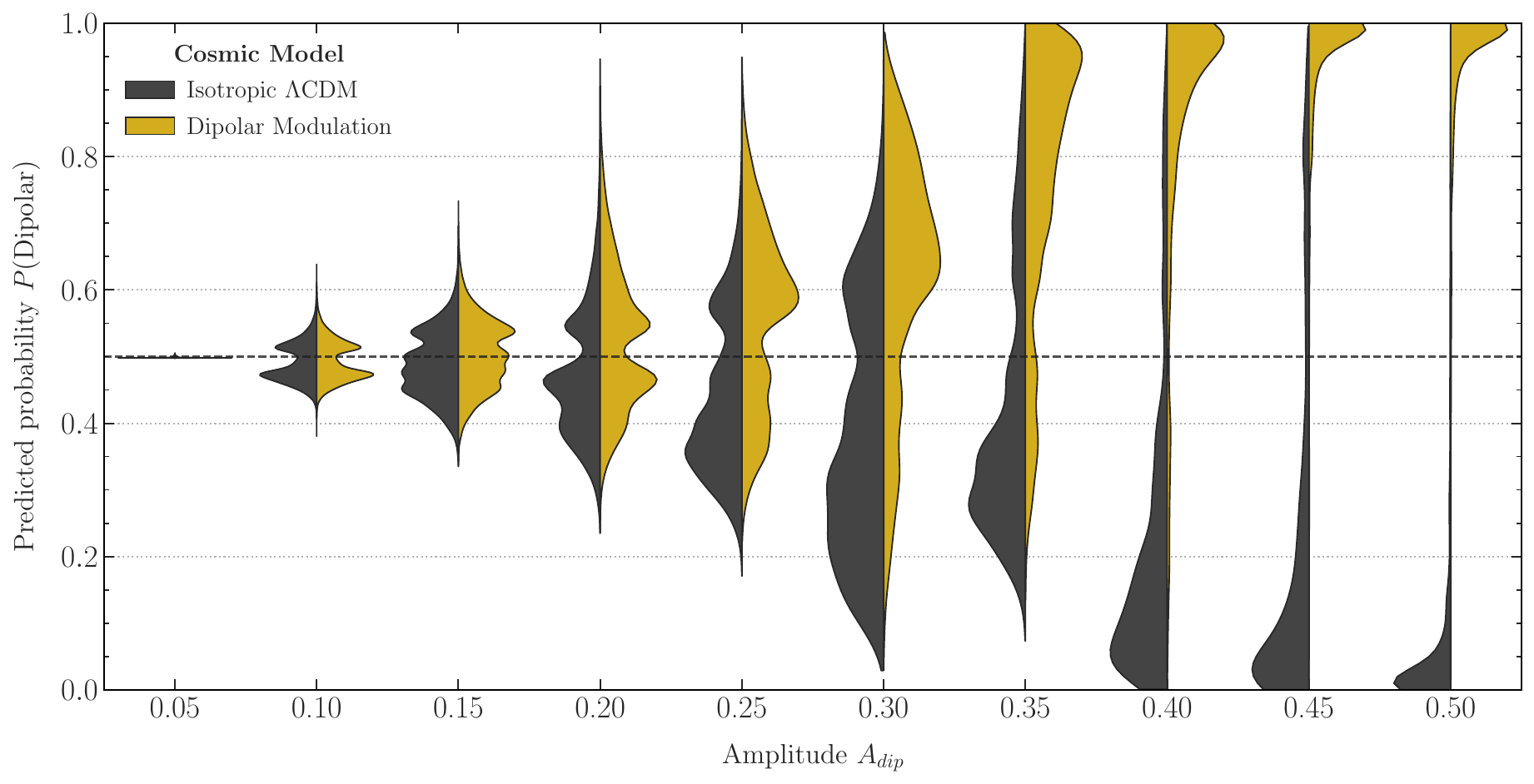}
        \caption{Dipolar modulation}
        \label{fig:2x2_c}
    \end{subfigure}
    \hfill
    \begin{subfigure}[b]{0.48\textwidth}
        \centering
        \includegraphics[width=\textwidth]{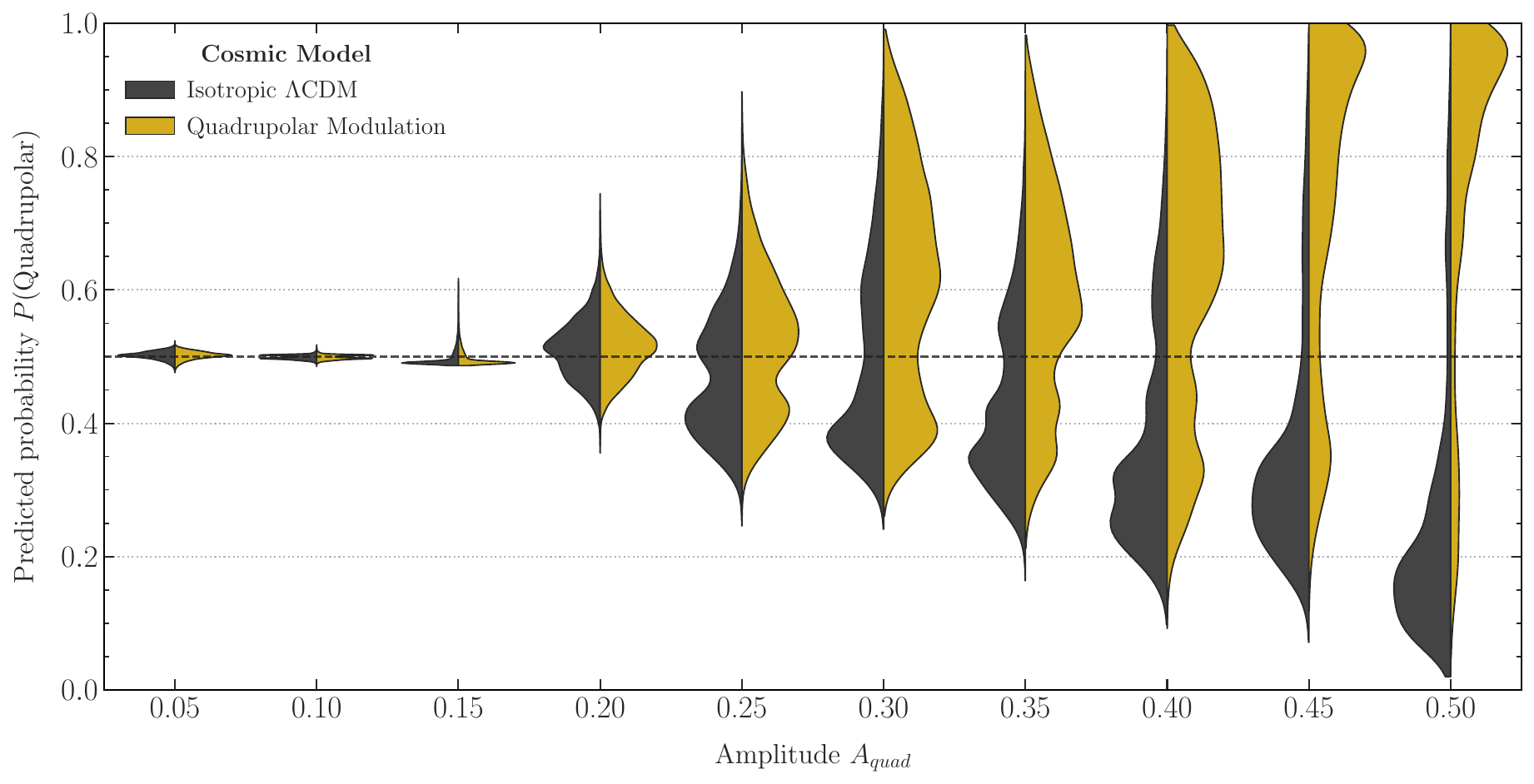}
        \caption{Quadrupolar modulation}
        \label{fig:2x2_d}
    \end{subfigure}
    \caption{Distribution of the predicted probability of the anisotropic class (yellow) on the test set, for the architecture with $C_\ell$ (MVs~+~$C_\ell$), as a function of the amplitude of the anisotropy. \textbf{(a)}~$E_1$ topology, as a function of $L/L_{\rm LSS}$. \textbf{(b)}~Bianchi VII$_0$ ($\eta$). \textbf{(c)}~Dipolar modulation ($A_{\rm dip}$). \textbf{(d)}~Quadrupolar modulation ($A_{\rm quad}$). In each violin, the left half (grey) corresponds to isotropic $\Lambda$CDM and the right half to the anisotropic model.}
    \label{fig:histograms_cl}
\end{figure*}

\subsection{Additional classification results}
\label{subsec:additional_class}

\subsubsection{Predicted-probability distributions with $\rm MVs + C_\ell$}
\label{subsubsec:hist_cl}

\cref{fig:histograms_cl} shows, for the variant with the addition of $C_\ell$ in the node features and in the pooling stage, the same distributions as in the right-hand panels of \cref{fig:all_results}. They agree with the accuracy curves of that figure: for $E_1$ the two classes are separated down to $L\approx0.35$ (accuracy $\approx1$), for Bianchi VII$_0$ the distributions leave $P=0.5$ already at $\eta\approx0.15$ and the separation is nearly complete at $\eta=1$ (accuracy $\approx0.98$), while for the two modulations the distributions are very similar to those of the baseline, as expected from the small gain in accuracy.

\subsubsection{Confusion matrices}
\label{subsubsec:conf_matrices}

\begin{figure*}[p]
    \centering
    \includegraphics[width=\textwidth]{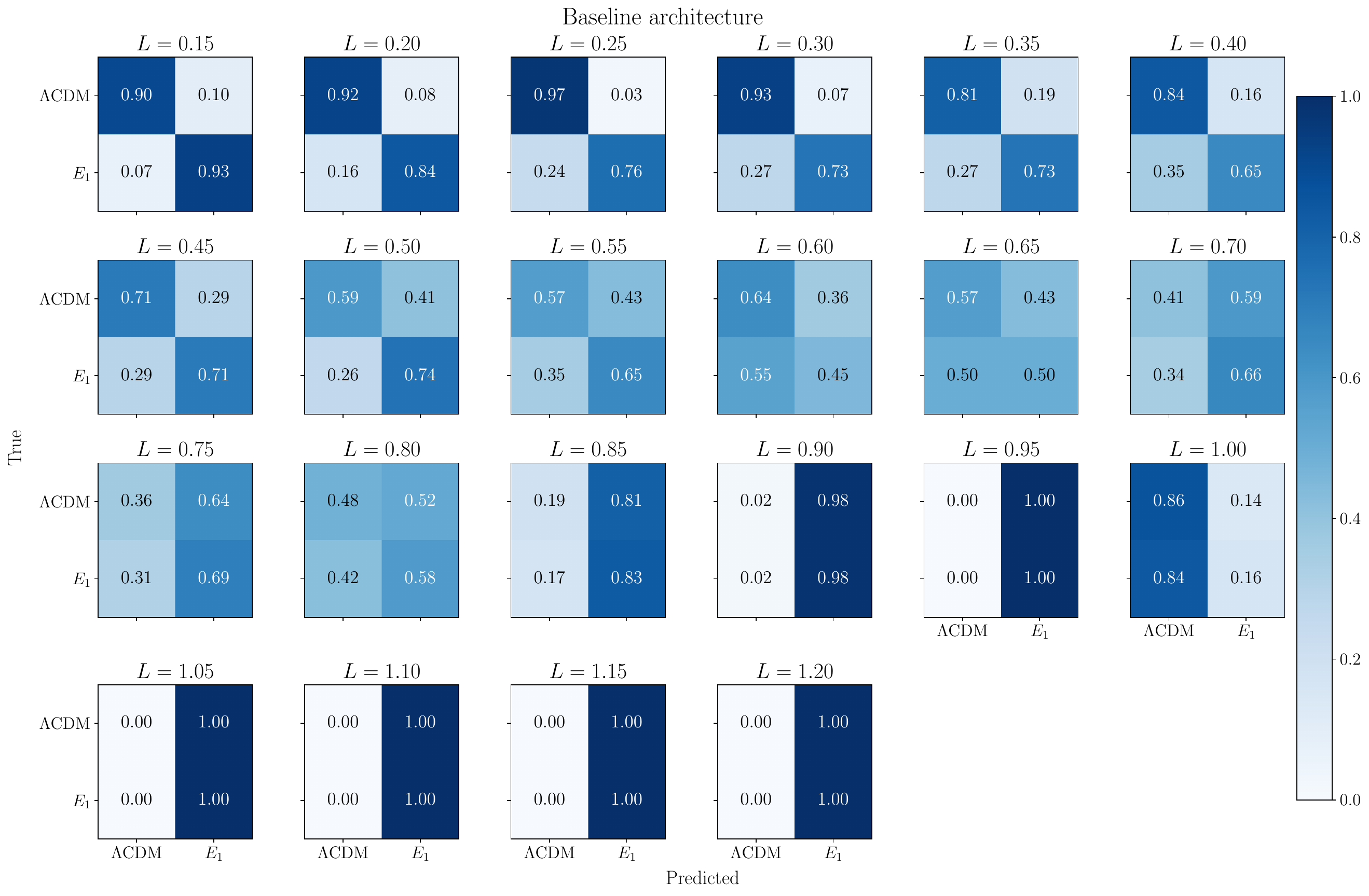}\\[0.3cm]
    \includegraphics[width=\textwidth]{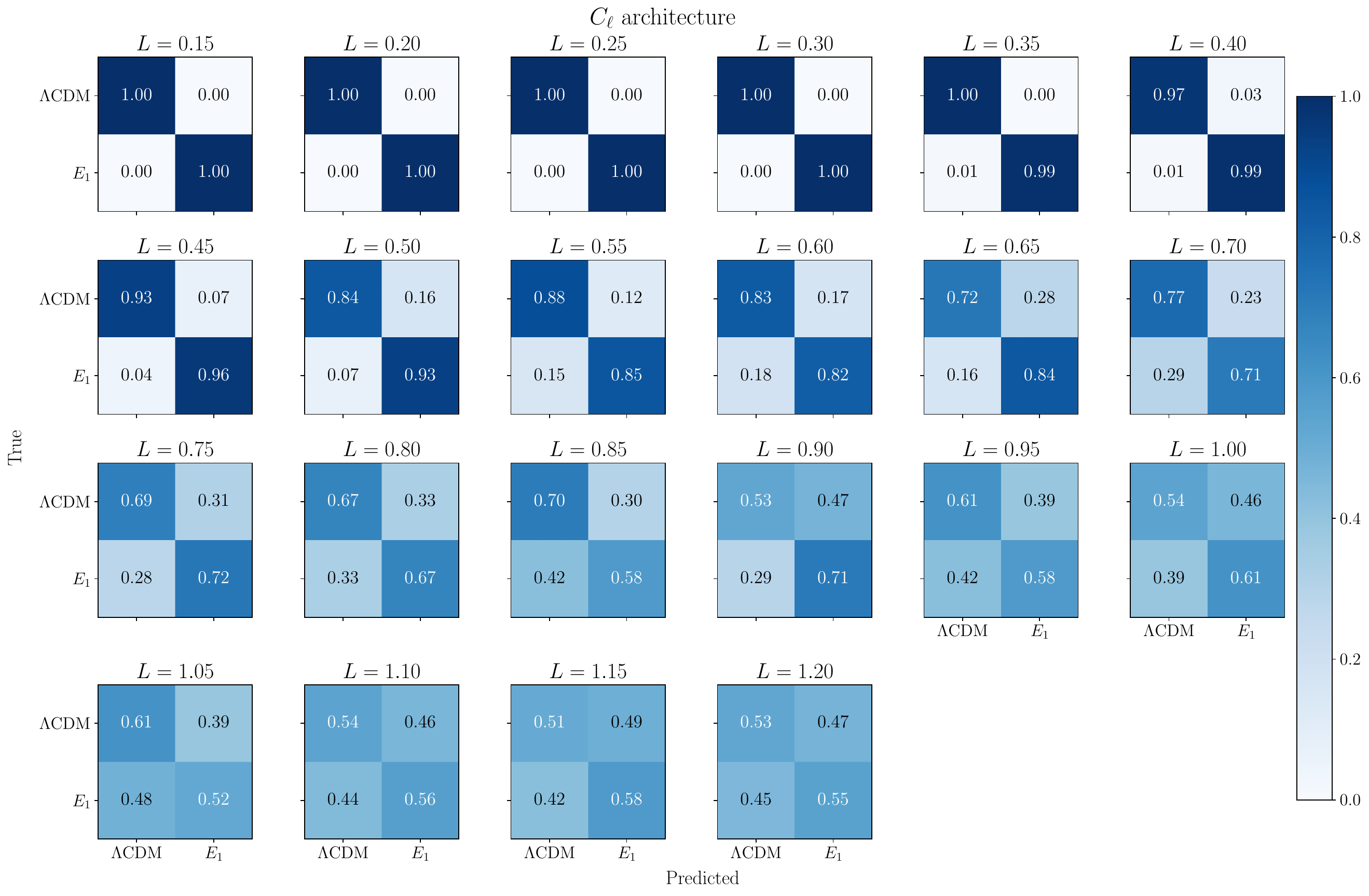}
    \caption{Confusion matrices for $E_1$ vs.\ $\Lambda\rm{CDM}$ $(E_{18})$ for each $L/L_{\rm LSS}$. \textit{Top:} baseline architecture. \textit{Bottom:} architecture with $C_\ell$.}
    \label{fig:cm_topology}
\end{figure*}

\begin{figure*}[p]
    \centering
    \includegraphics[width=0.80\textwidth]{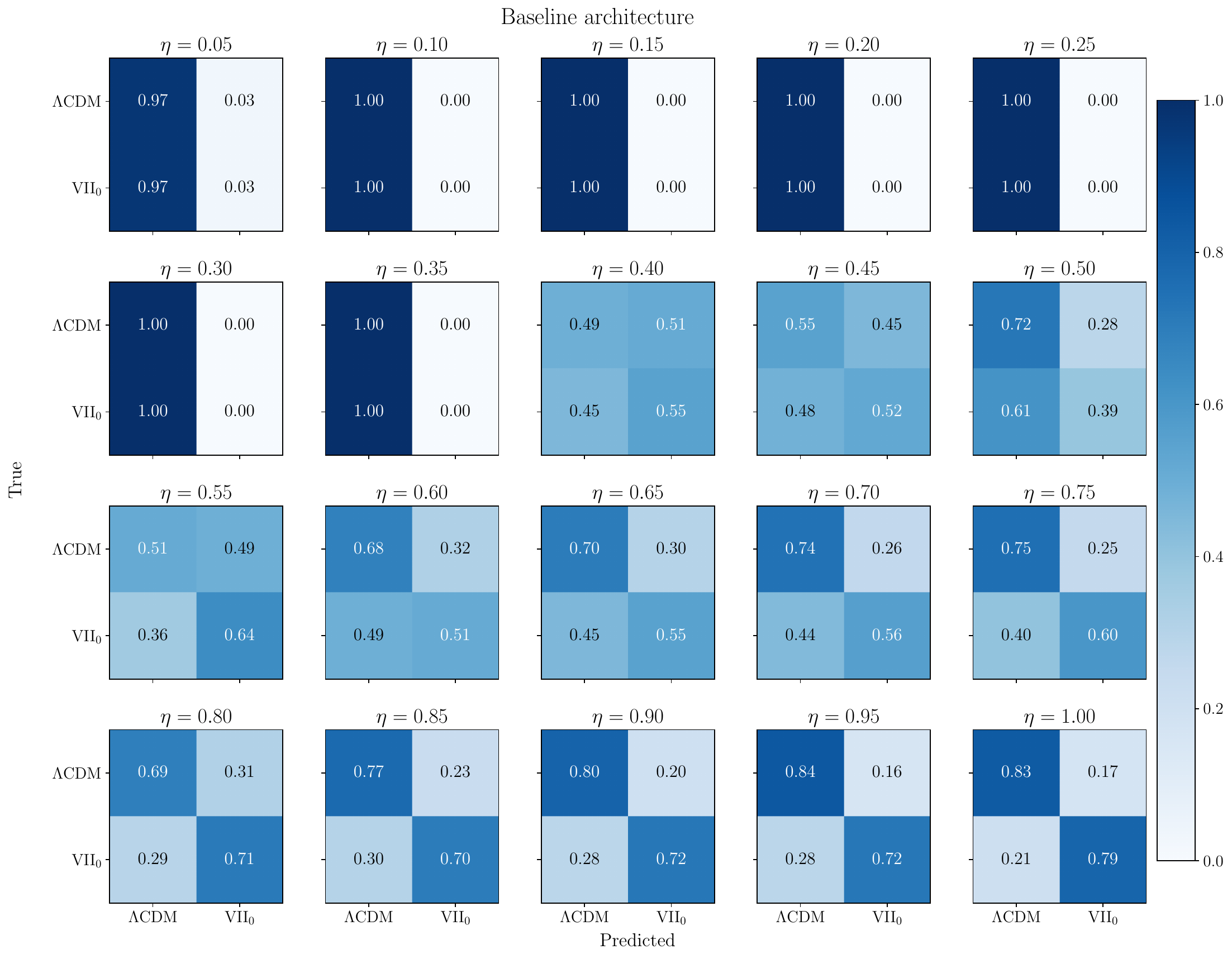}\\[0.3cm]
    \includegraphics[width=0.80\textwidth]{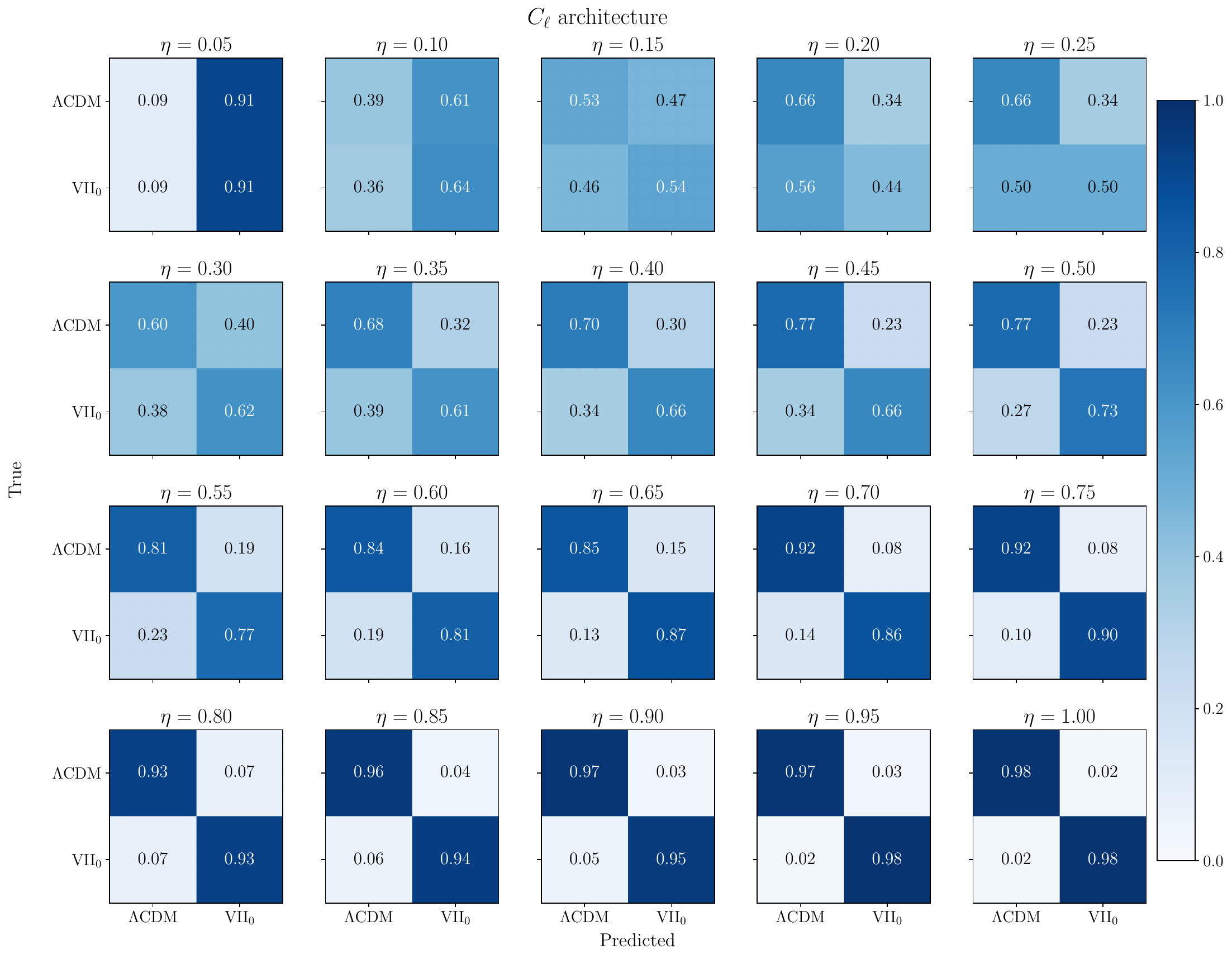}
    \caption{Confusion matrices for Bianchi VII$_0$ vs.\ $\Lambda\rm{CDM}$ for each $\eta$. \textit{Top:} baseline architecture. \textit{Bottom:} architecture with $C_\ell$.}
    \label{fig:cm_bianchi}
\end{figure*}

\begin{figure*}[p]
    \centering
    \includegraphics[width=0.80\textwidth]{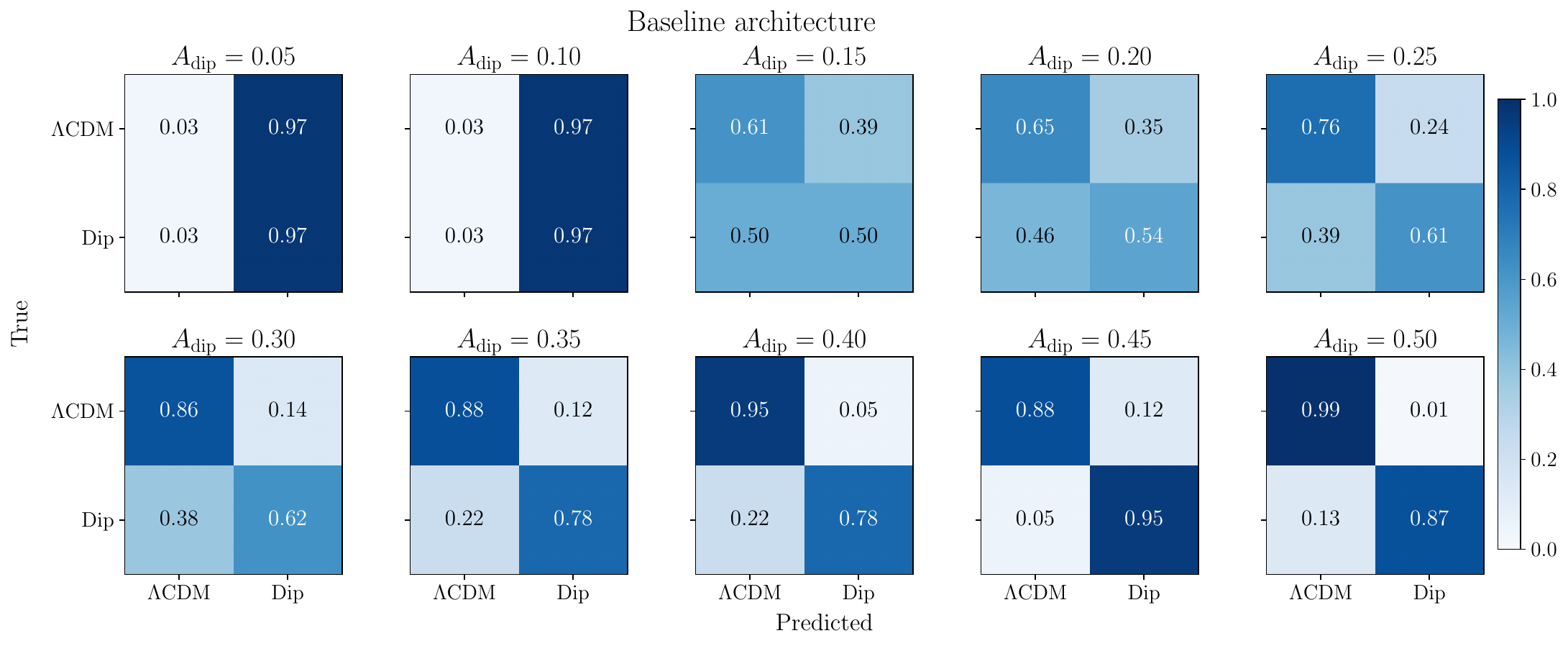}\\[0.8cm]
    \includegraphics[width=0.80\textwidth]{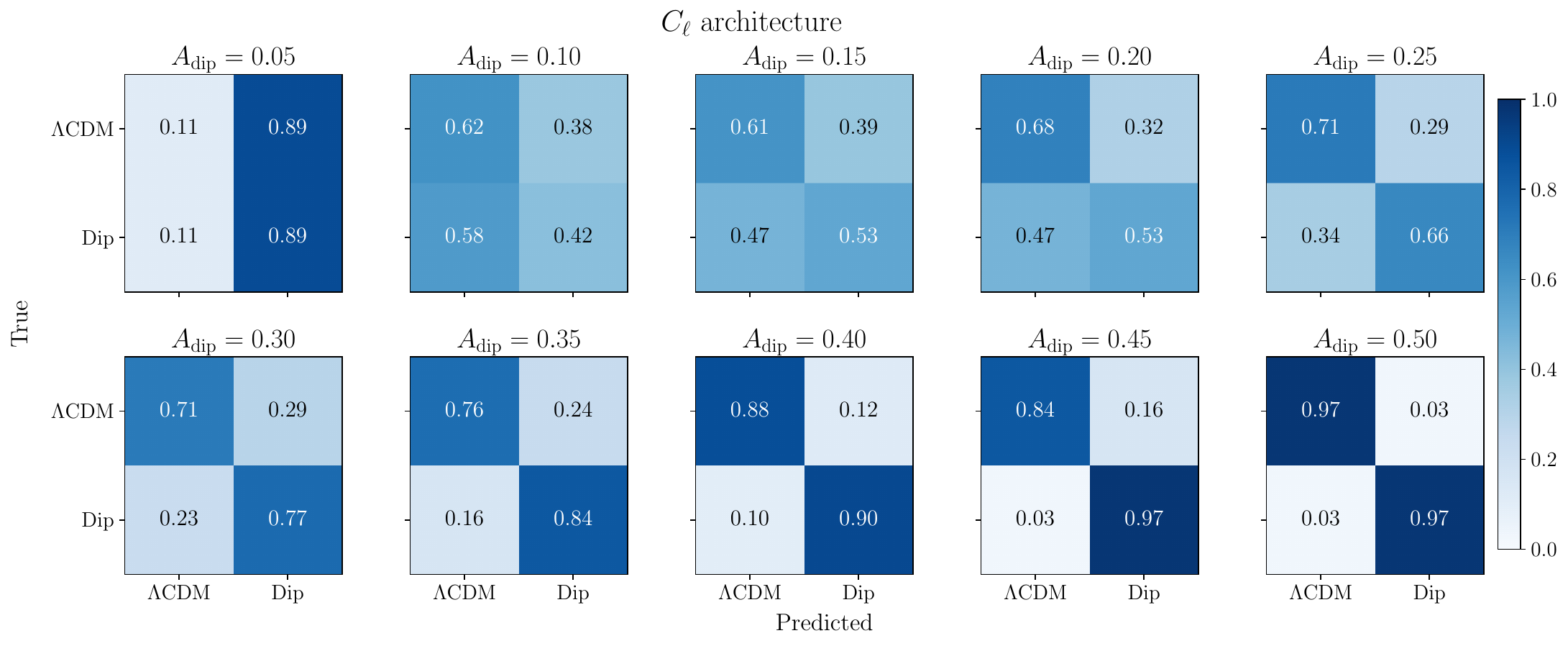}
    \caption{Confusion matrices for the dipolar modulation vs.\ $\Lambda\rm{CDM}$ for each $A_{\rm dip}$. \textit{Top:} baseline architecture. \textit{Bottom:} architecture with $C_\ell$.}
    \label{fig:cm_dipole}
\end{figure*}

\begin{figure*}[p]
    \centering
    \includegraphics[width=0.80\textwidth]{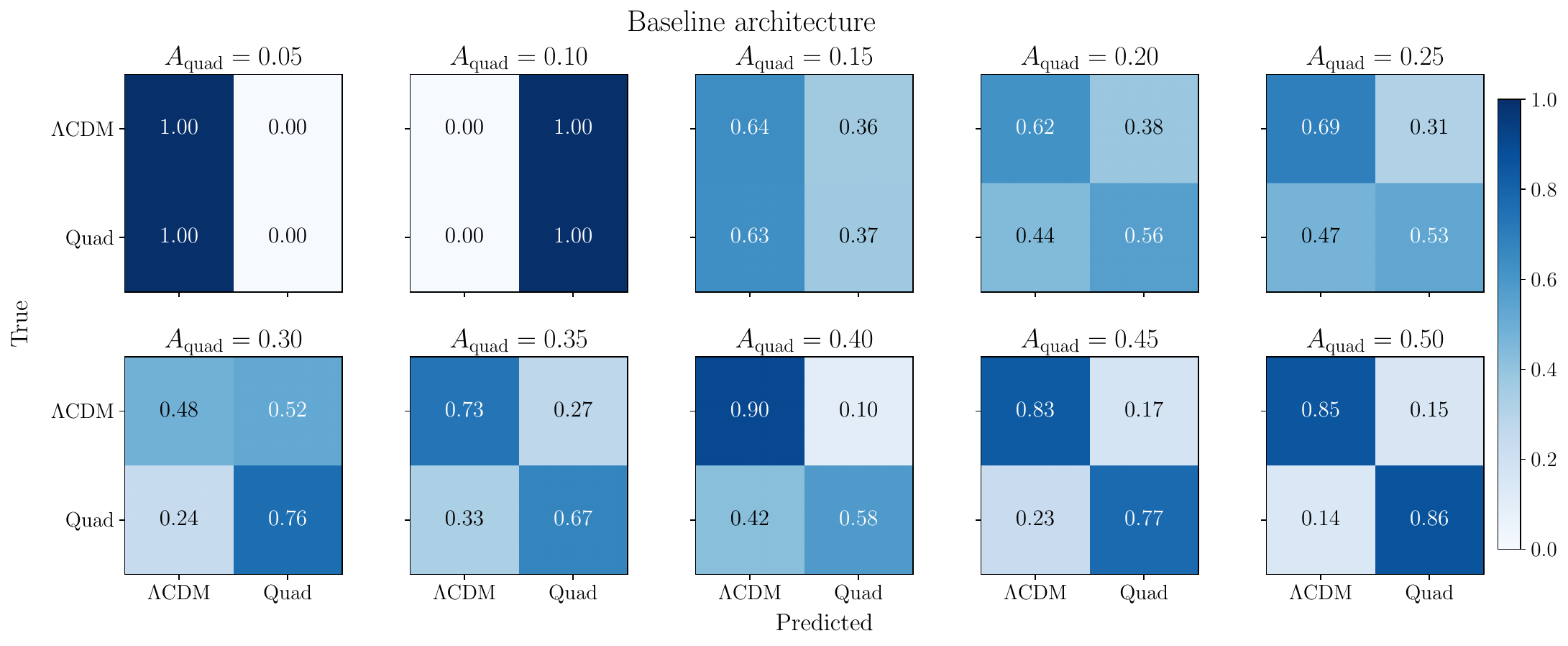}\\[0.8cm]
    \includegraphics[width=0.80\textwidth]{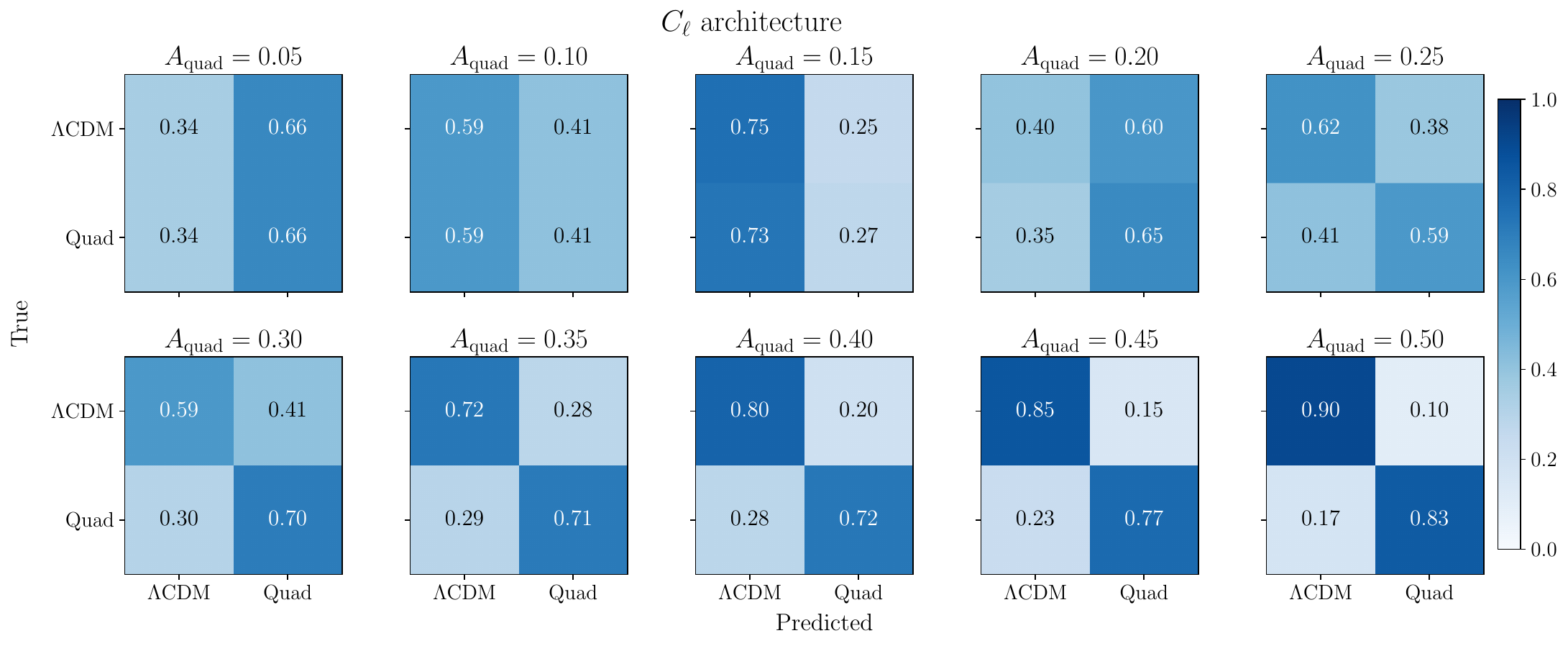}
    \caption{Confusion matrices for the quadrupolar modulation vs.\ $\Lambda\rm{CDM}$ for each $A_{\rm quad}$. \textit{Top:} baseline architecture. \textit{Bottom:} architecture with $C_\ell$.}
    \label{fig:cm_quad}
\end{figure*}

\cref{fig:cm_topology,fig:cm_bianchi,fig:cm_dipole,fig:cm_quad} show the confusion matrices on the test set for every model and every value of the parameter, for the baseline (top) and the $C_\ell$ architecture (bottom). Rows are the true class and columns the predicted class, normalized by row, so the diagonal entries are the fraction of correctly classified graphs of each class. Since the test set is balanced up to statistical fluctuations of the random split, the accuracy is their mean. Off-diagonal imbalance reveals asymmetric errors that the accuracy hides, for instance a network that systematically favours the isotropic class near the detection threshold.

\end{document}